\pdfoutput=1 
\documentclass[11pt]{article}

\usepackage[font=libertinus, citestyle=numeric]{kurbanlab}

\DeclareAffiliation{hbku}{%
  College of Science and Engineering, Hamad Bin Khalifa University, Doha, Qatar}

\DeclareAffiliation{tamu}{%
  Department of Computer and Electrical Engineering,
  Texas A\&M University, College Station, TX, USA}

\DeclareAffiliation{iub}{%
  Luddy School of Informatics, Computing, and Engineering,
  Indiana University Bloomington, Bloomington, IN, USA}

\usepackage{pgfplots}
\pgfplotsset{compat=1.17}
\usepgfplotslibrary{fillbetween}
\usetikzlibrary{arrows.meta,positioning,decorations.pathreplacing,patterns}
\definecolor{okblue}{HTML}{0072B2}
\definecolor{okverm}{HTML}{D55E00}
\definecolor{okgreen}{HTML}{009E73}
\usepackage{pifont}          
\usepackage{threeparttable}  
\algtext*{EndFor}
\counterwithin{theorem}{section}   

\providecommand{\Description}[1]{} 
\newcommand{\redflag}[1]{}

\newcommand{\yield}{Y}
\newcommand{\Prec}{\mathrm{Prec}}
\newcommand{\ind}[1]{\mathbf{1}\{#1\}}
\newcommand{\Ecap}{\mathcal{E}}

\title{Effort Reallocation in Self-Verifying LLM Agent Teams}
\RunningTitle{Effort reallocation in self-verifying LLM agent teams}

\Author{\"Omer B{\i}\c{c}akc{\i}o\u{g}lu}{iub}
\Author{Mehmet M. Dalkilic}{iub}
\Author[corresponding=hkurban@hbku.edu.qa, orcid=0000-0003-3142-2866]{Hasan Kurban}{hbku}

\CodeURL{https://github.com/KurbanIntelligenceLab/assay}

\begin{document}
\maketitle

\begin{abstract}
Autonomous problem-solving systems depend on solver agents to produce candidate solutions and on verifiers to evaluate them under a shared compute budget. 
Generating a fixed number of candidates per task is costly. In practice, as in self-debugging coding agents and test-driven repair loops, systems produce attempts sequentially and terminate the task when the verifier accepts a candidate solution, allowing unused attempts to return to the shared budget to fund remaining tasks.
We call this regime \emph{stop-and-ship}. 
In this paper, we study how a verifier's false accepts change the reliability of the output and use of a shared budget in such systems.
When false accepts are possible, hard tasks give up a larger fraction of their effort even if verifier error rates remain fixed. 
We define this fraction as \emph{forfeited effort}, relative to a verifier with equal sensitivity that never accepts wrong results. 
When attempts are independent and their rates remain stable, we derive forfeited effort in closed form at every attempt limit. 
We then introduce \textsc{Assay}, a log-and-replay method that measures verifier errors and replays stop-and-ship without treating the verifier as ground truth. 
We apply our framework to 4,080 logged attempts across 102 scientific coding tasks using four LLM agents. On these logs, measured forfeited effort matches its finite-sample prediction, as exchangeable attempts require, and the hardest tasks forfeit the largest share of effort.
\end{abstract}

\printkeywords

\section{Introduction}
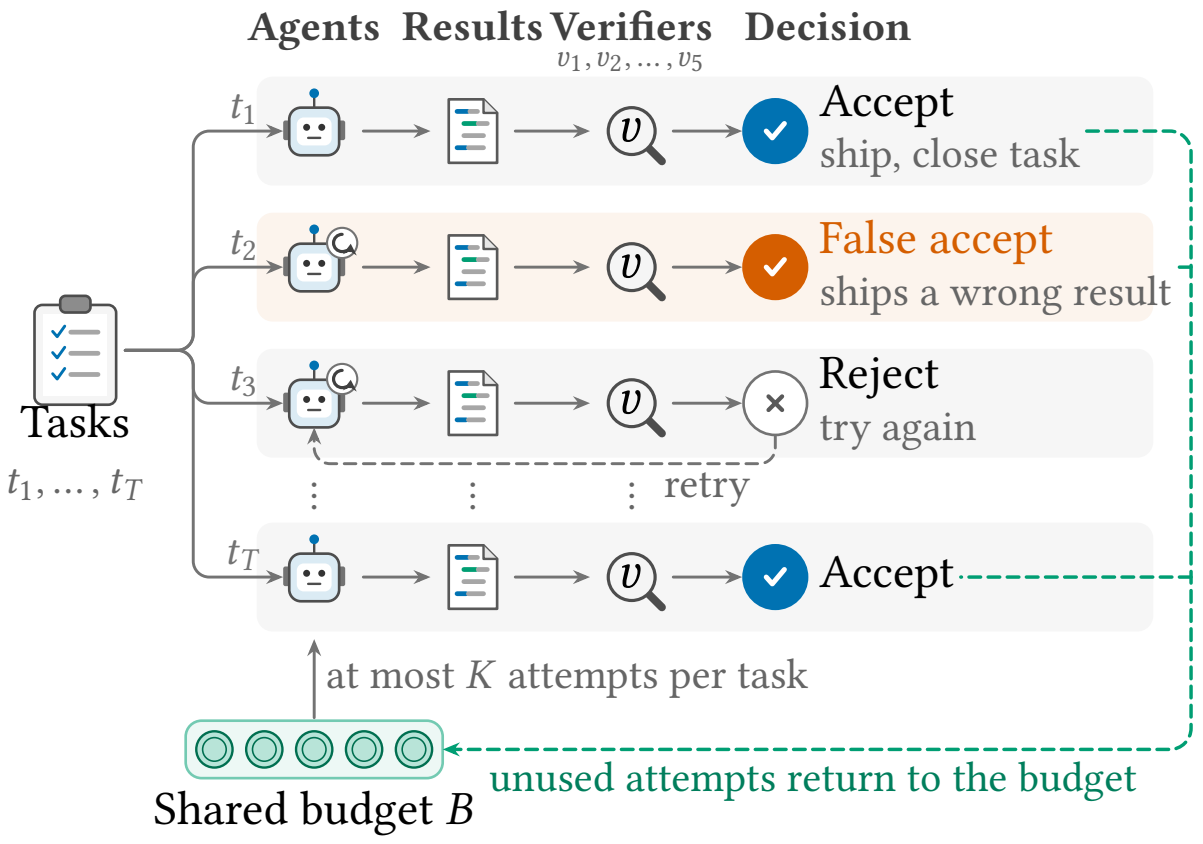
\begin{figure}[t]
\centering
\def\sm#1{{\scriptsize\textcolor{black!60}{#1}}}
\begin{tikzpicture}[font=\footnotesize, x=1cm, y=1cm,
  line cap=round, line join=round,
  flow/.style={-{Stealth[length=3.2pt, width=2.6pt]}, black!55, line width=0.55pt},
  rejflow/.style={flow, dash pattern=on 2.2pt off 1.4pt},
  relflow/.style={okgreen, line width=0.65pt, dash pattern=on 2.2pt off 1.4pt},
  lab/.style={anchor=west, align=left, inner sep=1pt},
  head/.style={font=\scriptsize\bfseries, text=black!75, anchor=base},
  robot/.pic={
    \draw[black!70, line width=0.45pt] (0,0.15) -- (0,0.235);
    \fill[okblue] (0,0.25) circle (0.032);
    \fill[black!55, rounded corners=0.4pt] (-0.205,-0.06) rectangle (-0.155,0.07);
    \fill[black!55, rounded corners=0.4pt] (0.155,-0.06) rectangle (0.205,0.07);
    \draw[black!70, line width=0.5pt, fill=okblue!14, rounded corners=2.2pt]
      (-0.165,-0.16) rectangle (0.165,0.155);
    \fill[white, rounded corners=1.3pt] (-0.115,-0.095) rectangle (0.115,0.09);
    \fill[black!80] (-0.05,0.025) circle (0.023) (0.05,0.025) circle (0.023);
    \draw[black!70, line width=0.45pt] (-0.04,-0.045) -- (0.04,-0.045);
    \coordinate (-n) at (0,0.28); \coordinate (-s) at (0,-0.16);
    \coordinate (-e) at (0.205,0); \coordinate (-w) at (-0.205,0);
  },
  debug/.pic={
    \draw[black!55, line width=0.4pt, fill=white] (0,0) circle (0.1);
    \draw[black!75, line width=0.6pt, -{Stealth[length=2.1pt, width=2.6pt]}]
      (90:0.057) arc[start angle=90, end angle=355, radius=0.057];
  },
  doc/.pic={
    \draw[black!65, line width=0.5pt, fill=white]
      (-0.16,-0.21) -- (-0.16,0.21) -- (0.07,0.21) -- (0.16,0.12) -- (0.16,-0.21) -- cycle;
    \draw[black!65, line width=0.45pt, fill=black!10]
      (0.07,0.21) -- (0.07,0.12) -- (0.16,0.12);
    \foreach \x/\y/\w/\c in {-0.105/0.13/0.07/okblue, -0.02/0.13/0.05/black!35,
        -0.06/0.05/0.08/okgreen, 0.035/0.05/0.06/black!35,
        -0.06/-0.03/0.13/black!35,
        -0.105/-0.11/0.06/okblue, -0.03/-0.11/0.1/black!35}
      \draw[\c, line width=0.9pt] (\x,\y) -- ++(\w,0);
    \coordinate (-e) at (0.16,0); \coordinate (-w) at (-0.16,0);
  },
  lens/.pic={
    \draw[black!70, line width=1.5pt] (0.11,-0.11) -- (0.2,-0.2);
    \draw[black!70, line width=0.6pt, fill=black!4] (0,0) circle (0.155);
    \node[inner sep=0pt, font=\small] at (0,0.005) {$v$};
    \coordinate (-e) at (0.155,0); \coordinate (-w) at (-0.155,0);
  },
  badge/.style={circle, minimum size=4.2mm, inner sep=0pt, line width=0.5pt},
  coin/.pic={
    \draw[okgreen!70!black, line width=0.45pt, fill=okgreen!28] (0,0) circle (0.12);
    \draw[okgreen!70!black, line width=0.3pt] (0,0) circle (0.078);
  },
  clip/.pic={
    \draw[black!70, line width=0.5pt, fill=black!4, rounded corners=1.5pt]
      (-0.27,-0.36) rectangle (0.27,0.3);
    \fill[white] (-0.21,-0.3) rectangle (0.21,0.24);
    \draw[black!70, line width=0.5pt, fill=black!45, rounded corners=1pt]
      (-0.1,0.25) rectangle (0.1,0.36);
    \foreach \y in {0.12,-0.02,-0.16}{
      \draw[okblue, line width=0.55pt] (-0.15,\y+0.005) -- ++(0.03,-0.035) -- ++(0.05,0.07);
      \draw[black!35, line width=0.9pt] (-0.03,\y) -- (0.15,\y);
    }
  }]
\foreach \x/\l in {2.0/Agents, 3.05/Results, 4.1/Verifiers}
  \node[head] at (\x,2.5) {\l};
\node[head, anchor=base west, inner sep=0pt] at (4.84,2.5) {Decision};
\node[anchor=base, inner sep=0pt, font=\tiny, text=black!60] at (4.1,2.33)
  {$v_1,v_2,\dots,v_5$};
\foreach \y/\c in {1.9/black!3.5, 1.0/okverm!7, 0.1/black!3.5, -1.05/black!3.5}
  \fill[\c, rounded corners=3pt] (1.62,\y-0.36) rectangle (7.55,\y+0.36);
\pic at (0.42,0.45) {clip};
\node[align=center, inner sep=1pt] at (0.42,-0.22) {Tasks\\[-1pt]\sm{$t_1,\dots,t_T$}};
\foreach \n/\y/\t in {1/1.9/$t_1$, 2/1.0/$t_2$, 3/0.1/$t_3$, T/-1.05/$t_T$}{
  \pic (a\n) at (2.0,\y) {robot};
  \pic (r\n) at (3.05,\y) {doc};
  \pic (v\n) at (4.1,\y) {lens};
  \draw[flow, rounded corners=3pt] (0.75,0.45) -- (1.2,0.45)
    |- node[pos=0.78, above, inner sep=1pt] {\scriptsize\t} (a\n-w);
  \draw[flow] ([xshift=1.2mm]a\n-e) -- ([xshift=-1.2mm]r\n-w);
  \draw[flow] ([xshift=1.2mm]r\n-e) -- ([xshift=-1.2mm]v\n-w);
}
\foreach \n in {2,3} \pic at ([shift={(-0.02,0.16)}]a\n-e) {debug};

\foreach \x in {2.0,3.05,4.1} \node[font=\scriptsize, text=black!60] at (\x,-0.52) {$\vdots$};
\node[badge, fill=okblue, draw=okblue] (d1) at (5.05,1.9) {};
\node[badge, fill=okverm, draw=okverm] (d2) at (5.05,1.0) {};
\node[badge, fill=white, draw=black!55] (d3) at (5.05,0.1) {};
\node[badge, fill=okblue, draw=okblue] (dT) at (5.05,-1.05) {};
\foreach \n in {1,2,T}
  \draw[white, line width=0.95pt] (d\n.center) ++(-0.06,0.0) -- ++(0.04,-0.045) -- ++(0.08,0.095);
\draw[black!65, line width=0.8pt] (d3.center) ++(-0.045,-0.045) -- ++(0.09,0.09)
  (d3.center) ++(-0.045,0.045) -- ++(0.09,-0.09);
\foreach \n in {1,2,3,T} \draw[flow] ([xshift=1.2mm]v\n-e) -- (d\n);
\node[lab] (l1) at (5.3,1.9) {Accept\\[-2pt]\sm{ship, close task}};
\node[lab, text=okverm] (l2) at (5.3,1.0) {False accept\\[-2pt]\sm{ships a wrong result}};
\node[lab] at (5.3,0.1) {Reject\\[-2pt]\sm{try again}};
\node[lab] (lT) at (5.3,-1.05) {Accept};
\draw[rejflow, rounded corners=3pt] (d3.south) -- (5.05,-0.3) -| (a3-s);
\node[anchor=north, inner sep=1.5pt] at (4.6,-0.3) {\sm{retry}};
\fill[okgreen!7, draw=okgreen!55, line width=0.5pt, rounded corners=3pt]
  (1.15,-2.38) rectangle (2.85,-2.0);
\foreach \j in {1,...,5} \pic at ({1.34+0.33*(\j-1)},-2.19) {coin};
\coordinate (bE) at (2.85,-2.19);
\node[anchor=north, inner sep=1.5pt] at (2.0,-2.4) {Shared budget $B$};
\draw[flow] (2.0,-1.98) -- node[right, inner sep=2pt]
  {\sm{at most $K$ attempts per task}} (2.0,-1.46);
\foreach \n in {l2,lT} \draw[relflow] (\n.east -| 7.8,0) -- (\n.east);
\draw[relflow, -{Stealth[length=3.2pt, width=2.6pt]}, rounded corners=4pt] (l1.east)
  -- (7.8,1.9) -- (7.8,-2.19) -- (bE);
\node[anchor=north, inner sep=2pt, text=okgreen!80!black] at (5.3,-2.19)
  {\scriptsize unused attempts return to the budget};
\end{tikzpicture}
\caption{Stop-and-ship under a shared budget. A label-free verifier $v$
checks each result without seeing correctness. A reject allows another
attempt, up to $K$ per task; an accept ships the result, closes the task and
returns its unused attempts, even when the result is wrong ($t_2$). Loops mark
self-debugging agents.}
\Description{A left-to-right flow diagram with one row per task, drawn with
small illustrations. A clipboard labeled Tasks t1 to tT branches into arrows
t1, t2, t3 and tT. In each row a solver agent, drawn as a small robot,
produces a result, drawn as a page of code, and the result goes to its own
verifier, drawn as a magnifying glass labeled v. Column headers read Agents,
Results, Verifiers and Decision; under Verifiers a small note lists v1, v2,
up to v5. The agents for t2 and t3 carry a
circular-arrow badge that marks self-debugging. The rows end in different decisions: t1 is
accepted, shipped and closed; t2, on an orange-tinted row, is a false accept
that ships a wrong result; t3 is rejected, and a dashed retry arrow returns to
its agent; tT is accepted. Dashed green lines from the three accepted rows
join and run down to a tray of coins under the agents, labeled shared budget B
and unused attempts return to the budget. An arrow from the budget up to the
agents is labeled at most K attempts per task.}
\label{fig:system}
\end{figure}

In a self-verifying LLM agent team, solver agents work through many tasks
under one shared attempt budget. Each attempt produces a candidate result, and
a verifier run by the team accepts or rejects it. The verifier may be an
execution check, a schema check, or an LLM judge. Stopping at the first
accept is already common practice: a self-debugging agent stops once its
program passes the tests it generated \citep{chen2025selfdebug}, and
generate-and-validate program repair accepts a patch that passes its test
suite \citep{qi2015plausibility}. Our analysis formalizes this rule for the case in
which attempts are independent runs (Assumption~\ref{a:iid}). Since ground truth is unavailable during
operation, the verifier's decision stands in for correctness. However,
verifiers might accept wrong answers as correct \citep{stroebl2024limits}. Patches
that pass every construction test still break undertested functionality
\citep{smith2015cure}, 31\% of the SWE-bench patches that one agent had
counted as resolved passed tests too weak to verify them
\citep{aleithan2024swebenchplus}, and LLM judges can be misled by superficial
cues \citep{zhao2025onetoken}; among failed AppWorld runs in which a coding
agent reports its own status, 75.8\% claim success
\citep{falsesuccess2026}. An
acceptance therefore decides two things at once: which result the team ships and
how much effort remains for the other tasks.

Existing evaluations capture important parts of this setting, but each
stops short of the quantity we need. Fixed-attempt benchmarks measure what
agents solve when every task receives the same number of attempts
\citep{chen2025scienceagentbench}. Because the attempt count is fixed, such a
benchmark never asks what a verifier's decision does to the budget. Studies of
imperfect verification do model the verifier, asking which candidate to
return, how its errors limit accuracy, what false positives do to retained
knowledge, and when to stop sampling or repair
\citep{stroebl2024limits,rocnreroll2025,avestimehr2026nova,adap2026,beacon2025,vrrstop2026}.
Where these analyses
model false accepts, however, they count each one as an error in the returned
or retained result, so a false accept costs quality and nothing else. Existing work studies how verifier
error changes the selected result, whereas we study how the same error
changes the effort a task receives.

In this paper, we study \emph{stop-and-ship} (Figure~\ref{fig:system}).
Attempts on a task arrive one at a time, and the first accepted result closes
the task and is shipped. The task's unused attempts then return to the shared
budget. A false accept closes the task
early, but it ships a wrong result and ends all work on that task. The task thereby gives up part of its expected attempts. We call that fraction \emph{forfeited effort}, measured against a reference verifier that accepts correct results equally often but never accepts a wrong one. The fraction is large and uneven. With a false-accept rate of 0.3, perfect sensitivity and no cap on attempts, 
a task solved 50\% of the time forfeits 23\% of its effort, and one solved 5\% of the 
time forfeits 85\% (Proposition~\ref{cor:withdraw}). We ask how much effort
a task forfeits in practice, and how that loss changes with task difficulty.
Measuring this needs both verifier error rates, so we estimate them offline
on logged attempts graded independently of the verifier. We make the
following contributions:
\begin{enumerate}
\item We formalize stop-and-ship evaluation under a shared budget and define
forfeited effort as the budget consequence of a false accept
(Sections~\ref{sec:model} and~\ref{sec:forfeit}).
\item We derive forfeited effort in closed form at every limit on attempts per
task.
We prove that harder tasks forfeit more whenever false accepts are possible
and the limit allows at least two attempts (Section~\ref{sec:theory}).
\item We introduce \textsc{Assay}, a log-and-replay procedure that estimates
both verifier error rates from independently graded attempts
(Section~\ref{sec:assay}).
\item We validate the forfeiture test on planted logs with known truth and apply \textsc{Assay} to 4,080 logged attempts by four LLM agents on 102 ScienceAgentBench tasks under five verifiers, for each agent alone and for the four as a team. Every verifier accepts more wrong work from a self-debugging agent, and measured forfeiture follows the accounting (Section~\ref{sec:exp}).
\end{enumerate}

Unlike a fixed-attempt success rate, forfeited effort records how verifier
decisions change both what a team ships and the effort each task receives.

\section{The Stop-and-Ship Regime}
\label{sec:model}
Stop-and-ship has three parts: agents, a verifier, and a protocol that decides
where the next attempt goes; we define each in turn.

A team of agents $\mathcal{A}=\{1,\dots,A\}$ faces tasks
$\mathcal{T}=\{1,\dots,T\}$. An \emph{attempt} is one complete run of an
agent's scaffold on one task, including any repair rounds inside the
scaffold. Each attempt produces a candidate \emph{artifact}, here a program
together with the files it writes. An attempt by agent $a$ on task $t$ is
\emph{correct} with probability $p_{a,t}$ under the benchmark's success
criterion, and we write $p_t$ when one agent is in play.

The team cannot observe correctness, so it decides
with a \emph{label-free verifier} $v$ that maps an artifact to accept or reject
without ground truth. The verifier may be a program, such as a test that the
artifact runs, or another agent, such as an LLM judge. Two rates describe it: sensitivity
$\eta_t=\Pr(v\text{ accepts}\mid\text{correct})$ and false-accept rate
$\alpha_t=\Pr(v\text{ accepts}\mid\text{incorrect})$. From these, the
\emph{yield rate} $r_t=p_t\eta_t$ is the chance an attempt is correct and
accepted, so it sets what a task delivers, and the \emph{close rate}
$q_t=r_t+(1-p_t)\alpha_t$ is the chance an attempt ends the task, so it sets
how long the task runs.

A policy spends attempts one at a time under a total
budget $B$. Before each attempt it picks an open task and an agent, using only
the history of accept and reject signals; it never sees correctness. A task
\emph{closes} at its first accept, and the accepted artifact is
\emph{shipped}, whether or not it is correct. The policy may also abandon a
task, and a persistence limit $K$, the cap, bounds the attempts on any one
task; a task that reaches the cap without an accept ships nothing. A run is
then summarized by $N_t$, the attempts spent on task $t$; by
$\yield$, the number of shipped artifacts that are correct; by
$\Prec_t=r_t/q_t$, the chance that a shipment from task $t$ is correct; and by
\emph{coverage}, the share of tasks that ship. Because a task stops at its
first accept, write $\Ecap(x,K)=\sum_{i=0}^{K-1}(1-x)^i=\bigl(1-(1-x)^K\bigr)/x$
for the expected number of attempts a task consumes when each attempt closes
it with probability $x>0$ and at most $K$ are allowed, with $\Ecap(0,K)=K$
and $\Ecap(x,\infty)=1/x$.

\begin{assumption}[Attempt exchangeability]\label{a:iid}
The attempts of agent $a$ on task $t$ and the verifier's decisions on them are
independent and identically distributed given the pair's rates
$(p_{a,t},\eta_{a,t},\alpha_{a,t})$, independent across agent--task pairs, and
independent of any randomization in the policy.
\end{assumption}

In words, each attempt is a fresh draw from the same distribution. So earlier
attempts do not change the next one, and neither $p$ nor the verifier's rates
$\eta$ and $\alpha$ rise or fall as attempts accumulate. Because agent--task
pairs are also independent of each other, every result below can be stated
for one agent on one task. We therefore drop the agent index and write $p_t$
for $p_{a,t}$, and likewise for $\eta$ and $\alpha$. When several agents work
on the same task, each agent--task pair counts separately in sums over tasks.
Dropping the index does not mean the verifier treats all agents alike: it may
be more lenient with one agent's artifacts than another's.
Section~\ref{sec:e2} measures whether this happens. This assumption is also
the idealization behind pass@$k$ \citep{chen2021codex}, and it breaks in the
same two cases. First, if an agent sees why its earlier attempts failed, a
later attempt depends on an earlier one. Second, if retries are near copies of
each other, they tend to succeed or fail together. Our logging rules out the
first case by design, because each attempt starts from scratch without seeing
earlier outcomes. It limits the second case by sampling at temperature 0.7,
which keeps attempts distinct. Section~\ref{sec:e4} then tests on the logs
whether attempt order carries information.

\section{Forfeited Effort}
\label{sec:theory}
A false accept closes a task early, so the task receives fewer attempts than
it would under a verifier that never accepts a wrong result. This section
prices that loss. We first prove that the false-accept rate $\alpha$ does not change
the chance that an attempt ships a correct result (Section~\ref{sec:yield}). We then define forfeited
effort against a reference verifier and derive it in closed form
(Section~\ref{sec:forfeit}). Next, we let $\alpha$ vary with
difficulty (Section~\ref{sec:corr}) and ask where forfeited attempts should be
spent and what a team can observe (Section~\ref{sec:alloc}).
Section~\ref{sec:exp} tests the predictions these results make.

\subsection{What an attempt converts into}
\label{sec:yield}

A stopping rule decides how many attempts a task receives. It cannot change
what an attempt is worth, because whether attempt $j$ happens is settled
before the attempt is drawn. Every attempt on task $t$ therefore has the same
chance $p_t\eta_t$ of being correct and accepted, whatever $\alpha_t$.

\begin{lemma}[Yield decomposition]\label{lem:wald}
Under Assumption~\ref{a:iid}, for any policy that closes tasks on accept,
$\mathbb{E}[\yield]=\sum_{t\in\mathcal{T}}r_t\,\mathbb{E}[N_t]$. In particular,
correct shipments per attempt spent on task $t$ equal
$\mathbb{E}[\yield_t]/\mathbb{E}[N_t]=p_t\eta_t$ for every $\alpha_t$ and every
cap $K$.
\end{lemma}

The lemma is Wald's equation \citep{wald1945sequential} applied to each task
(Appendix~A.4). Sensitivity is thus a throughput parameter, and the false-accept rate is not.
A conservative verifier therefore buys precision with sensitivity, and so with
throughput, while a permissive verifier gives up precision and gets no
throughput back. False accepts, then, do not waste budget; they move it.

\subsection{The forfeiture identity}
\label{sec:forfeit}
To price that move, we compare each task with the same task under a
\emph{reference verifier} that has the same sensitivity but never accepts a wrong
result. The reference is a device, not a deployable alternative: holding
sensitivity fixed isolates what the false-accept rate does, and labeled logs
let us build the reference offline (Section~\ref{sec:assay}).

\begin{proposition}[Forfeited effort]\label{cor:withdraw}
Fix $K\in\{1,2,\dots\}\cup\{\infty\}$ and compare task $t$ served to closure
under the verifier $(\eta_t,\alpha_t)$ with the same task served under the same
cap by the reference verifier, with sensitivity $\eta_t$ and $\alpha=0$. The
fraction of effort task $t$ forfeits is
\begin{equation}\label{eq:wk}
W_t^{(K)}=1-\frac{\Ecap(q_t,K)}{\Ecap(r_t,K)},
\end{equation}
where $\Ecap(x,K)$ is the expected number of attempts a task consumes when
each attempt closes it with probability $x$ (Section~\ref{sec:model}); a task with
$q_t=0$ never closes, and we set $W_t^{(\infty)}=0$. When
$q_t>0$ and $K\to\infty$, $W_t^{(K)}$ becomes the shipment error rate,
\begin{equation}\label{eq:winf}
W_t^{(\infty)}=1-\frac{r_t}{q_t}=1-\Prec_t .
\end{equation}
\end{proposition}

We call $W_t^{(K)}$ the \emph{forfeiture} of task $t$. Its limiting form needs no reference: averaged over a backlog, \eqref{eq:winf} is one
minus the mean shipment precision, estimated by labeling the shipped artifacts.

Forfeiture falls as tasks get easier, because the reference arm's close rate
$r_t=p_t\eta_t$ grows in proportion to $p_t$, while the verifier's close
rate $q_t$ keeps a floor $\alpha_t$; a finite cap never reverses this.

\begin{proposition}[Regressivity at every persistence limit]\label{prop:regress}
Let $\eta_t\in(0,1]$, $\alpha_t\in(0,1]$ and
$K\in\{2,3,\dots\}\cup\{\infty\}$. Then $W_t^{(K)}$ is strictly decreasing in
$p_t$ on $(0,1)$.
\end{proposition}

This means that a team gives up the largest share of effort on the tasks it
solves least often, that is, its hardest tasks. For $K=\infty$ the derivative
of $W_t^{(\infty)}$ in $p_t$ is $-\alpha_t\eta_t/q_t^2<0$; for finite $K$ the
claim reduces to the monotonicity of the derivative of a log-sum-exp.
Appendix~A.4 gives the full proofs and numerical checks.

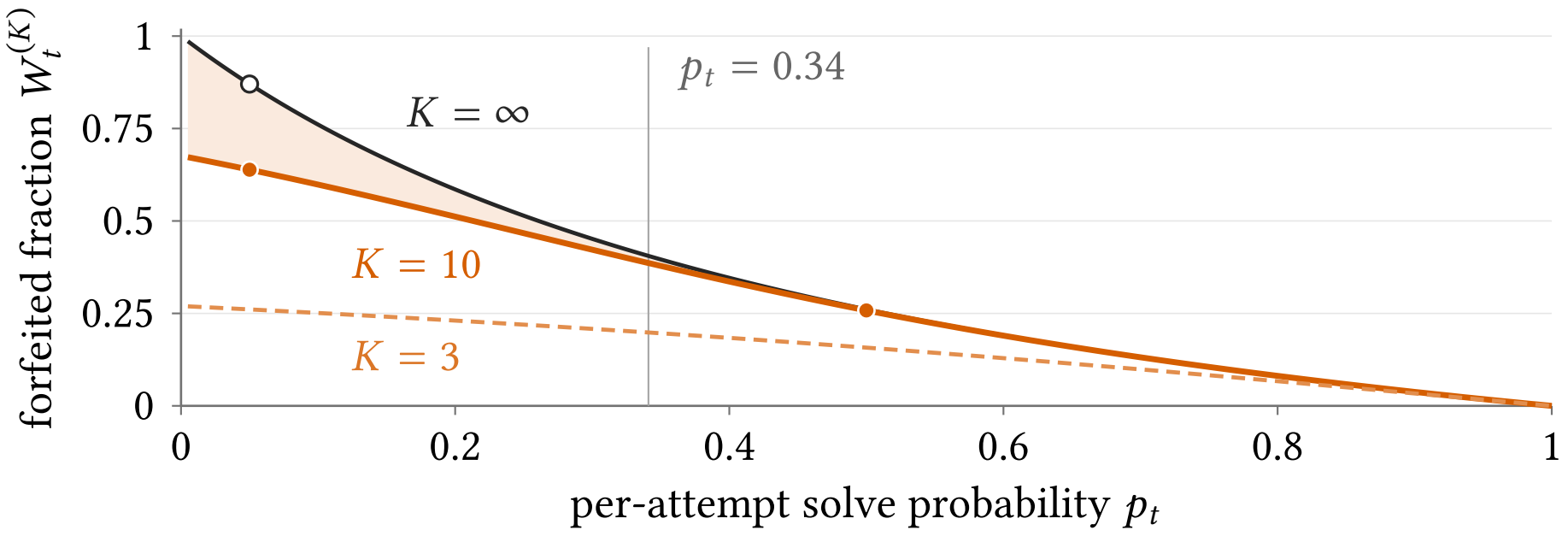
\begin{figure}[t]
\centering
\begin{tikzpicture}
\pgfmathsetmacro{\WHten}{1-((1-(1-(0.05*0.85+0.95*0.3))^10)/(0.05*0.85+0.95*0.3))/((1-(1-0.05*0.85)^10)/(0.05*0.85))}
\pgfmathsetmacro{\WEten}{1-((1-(1-(0.5*0.85+0.5*0.3))^10)/(0.5*0.85+0.5*0.3))/((1-(1-0.5*0.85)^10)/(0.5*0.85))}
\pgfmathsetmacro{\WHinf}{0.95*0.3/(0.05*0.85+0.95*0.3)}
\begin{axis}[
  width=0.8\columnwidth, height=4.5cm,
  axis lines=left, axis line style={-, black!55, line width=0.5pt},
  xlabel={per-attempt solve probability $p_t$},
  ylabel={forfeited fraction $W_t^{(K)}$},
  xmin=0, xmax=1, ymin=0, ymax=1.02,
  xtick={0,0.2,0.4,0.6,0.8,1}, ytick={0,0.25,0.5,0.75,1},
  tick align=outside, major tick length=2pt, tick style={black!55, line width=0.4pt},
  tick label style={font=\small}, label style={font=\small},
  ymajorgrids, grid style={black!10, line width=0.3pt},
  ylabel style={yshift=-3pt}, xlabel style={yshift=2pt},
  clip=false]
\addplot[name path=winf, draw=none, samples=200, domain=0.005:1]
  {(1-x)*0.3/(x*0.85+(1-x)*0.3)};
\addplot[name path=wten, draw=none, samples=200, domain=0.005:1]
  {1-((1-(1-(x*0.85+(1-x)*0.3))^10)/(x*0.85+(1-x)*0.3))/((1-(1-x*0.85)^10)/(x*0.85))};
\addplot[okverm!13] fill between[of=winf and wten];
\draw[black!35, line width=0.4pt] (axis cs:0.341,0) -- (axis cs:0.341,0.97);
\addplot[black!85, line width=0.9pt, samples=200, domain=0.005:1]
  {(1-x)*0.3/(x*0.85+(1-x)*0.3)};
\addplot[okverm, line width=1.3pt, samples=200, domain=0.005:1]
  {1-((1-(1-(x*0.85+(1-x)*0.3))^10)/(x*0.85+(1-x)*0.3))/((1-(1-x*0.85)^10)/(x*0.85))};
\addplot[okverm!70, line width=0.9pt, dash pattern=on 3pt off 1.8pt, samples=200, domain=0.005:1]
  {1-((1-(1-(x*0.85+(1-x)*0.3))^3)/(x*0.85+(1-x)*0.3))/((1-(1-x*0.85)^3)/(x*0.85))};
\addplot[only marks, mark=*, mark size=1.8pt, mark options={fill=okverm, draw=white, line width=0.5pt}]
  coordinates {(0.05,\WHten) (0.5,\WEten)};
\addplot[only marks, mark=*, mark size=1.8pt, mark options={fill=white, draw=black!85, line width=0.6pt}]
  coordinates {(0.05,\WHinf)};
\node[font=\small, anchor=south west, inner sep=1pt, text=black!85] at (axis cs:0.16,0.74) {$K=\infty$};
\node[font=\small, anchor=north west, inner sep=1pt, text=okverm] at (axis cs:0.12,0.44) {$K=10$};
\node[font=\small, anchor=north west, inner sep=1pt, text=okverm!85] at (axis cs:0.12,0.19) {$K=3$};
\node[font=\small, anchor=south west, inner sep=1pt, text=black!60] at (axis cs:0.358,0.84) {$p_t=0.34$};
\end{axis}
\end{tikzpicture}
\caption{Forfeiture falls with the solve probability at every cap above one
attempt (Proposition~\ref{prop:regress}). Forfeited fraction $W_t^{(K)}$ from
\eqref{eq:wk}, computed for $\eta=0.85$ and $\alpha=0.3$, a better verifier
than the judges of Table~\ref{tab:verifiers}. Shaded: the gap between the limit
and $K=10$; right of $p_t=0.34$ the two lie within about 5\%. Dots: a hard task
($p_t=0.05$) and an easier one ($p_t=0.5$) at $K=10$; open: the hard task with no cap.}
\Description{Three decreasing curves of the forfeited fraction against the
per-attempt solve probability from zero to one: the limit with no cap (solid
black), a cap of ten (thick solid orange-red) and a cap of three (dashed),
each labeled directly. The region between the limit and the cap-of-ten curve
is shaded; it is widest at low solve probability. A thin gray vertical line
marks p equal to 0.34. Filled dots on the cap-of-ten curve at p equal to 0.05
and 0.5 mark a hard and an easier task, at 0.64 and 0.26; an open dot marks the
hard task's no-cap value, 0.87.}
\label{fig:identity}
\end{figure}

\begin{remark}[The cap is not a technicality]\label{rem:cap}
A finite cap always pulls forfeiture below its limit. The definition of
$\Ecap$ gives $x\Ecap(x,K)=1-(1-x)^K$, and $q_t\ge r_t$, so
\begin{align*}
q_t\Ecap(q_t,K) &= 1-(1-q_t)^K\\
&\ge 1-(1-r_t)^K = r_t\Ecap(r_t,K).
\end{align*}
Dividing both sides by $q_t\Ecap(r_t,K)$ gives
\begin{equation*}
W_t^{(K)}=1-\frac{\Ecap(q_t,K)}{\Ecap(r_t,K)}\le1-\frac{r_t}{q_t}=1-\Prec_t .
\end{equation*}
At the parameters of Figure~\ref{fig:identity} the gap is largest on hard
tasks, whose reference arm closes at the small rate $r_t$ and is truncated
most; in general the gap need not be monotone in $p_t$. Our logs hold ten
attempts per agent--task pair, so any forfeiture we measure is under a cap of
at most ten. We therefore test the finite-cap form \eqref{eq:wk} itself, since
its limit \eqref{eq:winf} would overstate forfeiture, by the shaded gap in
Figure~\ref{fig:identity} at $K=10$.
\end{remark}

\subsection{Where false accepts fall}
\label{sec:corr}
Proposition~\ref{prop:regress} holds a verifier's rates fixed while difficulty
varies. A real verifier, however, may be easier to fool on some tasks than on
others, so its false-accept rate $\alpha_t$ can change with difficulty. We
compare it with a verifier with the same mean false-accept rate on every task. Suppose first that false accepts concentrate on the tasks the
solver fails. Those tasks produce the most wrong attempts, so a high
$\alpha_t$ there turns many of them into shipments. Attempt-pooled precision,
the share of accepted attempts that are correct, therefore cannot exceed that
verifier's. Forfeiture also rises with $\alpha_t$ at fixed $p_t$ and $\eta_t$,
so hard tasks forfeit more and easy tasks less. The gap between the hardest
and the easiest task's forfeiture therefore cannot shrink, and the two
forfeiture profiles cross at most once. If false accepts instead concentrate on the tasks
the solver solves, both effects reverse. Appendix~A.3 proves both results for
attempt-pooled precision, the quantity an equal-attempt log measures; the
first follows from Chebyshev's sum inequality. A verifier's mean false-accept
rate therefore does not settle its cost: where its false accepts fall matters
as well. The theory does not say which case a given verifier is in, so the
direction has to be measured. Labeled logs give it as the correlation between
a verifier's false-accept rate and task difficulty, and
Section~\ref{sec:family} reports it for two LLM judges.

\subsection{Where forfeited effort goes, and what a team can see}
\label{sec:alloc}
The attempts a task forfeits can be spent on other tasks, so the question is where a
budget should go. Lemma~\ref{lem:wald} answers this in part, because each
attempt on task $t$ yields $r_t$ correct shipments in expectation. A task,
however, absorbs only $1/q_t$ attempts, in expectation, before it closes.
Choosing where to spend is therefore a fractional knapsack problem (Appendix~A.1). The greedy rule serves tasks in descending $r_t$,
and it is optimal when the rates are known and each task has one agent. By
contrast, the uniform per-task budget that agent benchmarks award is optimal
only in special cases (Appendix~A.1). The informative report is therefore
yield and precision against budget under a stated policy. The greedy rule
needs the rates, though: estimates of $r_t$ that are off by at most
$\varepsilon$ cost at most $2\varepsilon B$ in expected yield.

A team cannot estimate $r_t$ directly, because $r_t$ depends on correctness,
which the team never sees. Instead, it sees only accepts, which arrive at the
rate $q_t=\alpha_t+p_t(\eta_t-\alpha_t)$, a straight line in $p_t$ with slope
$\eta_t-\alpha_t$. With known rates, inverting this line recovers $p_t$
whenever $\eta_t\ne\alpha_t$; this is the Rogan--Gladen correction
\citep{rogan1978prevalence} (Appendix~A.2). Yet the inversion divides by
$\eta_t-\alpha_t$, so its variance grows as $(\eta_t-\alpha_t)^{-2}$. The
margin $\eta-\alpha$ (Youden's $J$), and not raw accuracy, therefore governs how well a team can
tell its hard tasks from its easy ones. Ranking, however, needs neither the
inversion nor known rates. When the rates do not vary across tasks and
$\eta>\alpha$, $q_t$ rises with $p_t$ just as $r_t$ does. Ranking by accept
rate then gives the optimal order, and Section~\ref{sec:stopsel} replays this
label-free rule as the \textsc{Index} policy.

\section{\textsc{Assay}: A Log-and-Replay Measurement Protocol}
\label{sec:assay}
\textsc{Assay} logs $M$ attempts per agent--task pair without stopping, grades each attempt once with the gold grader and once per verifier, and replays any stopping rule on the logged verdicts (Algorithm~\ref{alg:assay}). Every result of Section~\ref{sec:theory} is stated in $\eta$ and $\alpha$, so testing them requires both rates for the verifiers the agents stop on, measured without letting any verifier decide what is correct; the gold labels make that possible.

\begin{algorithm}[H]
\caption{\textsc{Assay}. $\tau_K(d)=\min\bigl(K,\min\{j:d_j=1\}\bigr)$ is the
number of attempts a task consumes under accept sequence $d$; $d\wedge c$ is the
reference verifier, which accepts only correct attempts.}
\label{alg:assay}
\begin{algorithmic}[1]
\Require agents $\mathcal{A}$, tasks $\mathcal{T}$, verifiers $\mathcal{V}$,
gold grader $g$, attempts $M$, cap $K\le M$, strata $S$, policies $\Pi$
\Ensure $\hat\eta_v,\hat\alpha_v$, also per agent; $\hat W^{(K)}_s,\bar W^{(K)}_s$; their
mean gap $D$ and its null; policy reports
\For{$(a,t)\in\mathcal{A}\times\mathcal{T}$, $j=1,\dots,M$}
\Comment{no stop at accept}
  \State $x\gets$ attempt of $a$ on $t$;\ \ $c_{a,t,j}\gets g(x)$; log its cost\label{alg:log}
  \State $d^v_{a,t,j}\gets v(x)$ for every $v\in\mathcal{V}$
\EndFor
\For{$v\in\mathcal{V}$}
  \State $\hat\eta_v\gets\mathrm{mean}(d^v\mid c{=}1)$;\ \
  $\hat\alpha_v\gets\mathrm{mean}(d^v\mid c{=}0)$\label{alg:rates}
\EndFor
\State $\tilde p_{a,t}\gets\overline{c_{a',t,\cdot}}$ over $a'\ne a$;\ \
split pairs into $S$ equal strata by $\tilde p$\label{alg:strata}
\For{$v\in\mathcal{V}$, $(a,t)\in\mathcal{A}\times\mathcal{T}$}
  \State $n_{a,t}\gets\tau_K(d^v_{a,t})$;\ \
  $n^{\mathrm{ref}}_{a,t}\gets\tau_K(d^v_{a,t}\wedge c_{a,t})$
  \Comment{logged order}\label{alg:replay}
  \State $\bar n_{a,t},\bar n^{\mathrm{ref}}_{a,t}\gets$ means over all orders\Comment{finite-sample \eqref{eq:wk}}\label{alg:predict}
\EndFor
\For{$v\in\mathcal{V}$, stratum $s$}
  \State $\hat W^{(K)}_s\gets1-\sum_{(a,t)\in s}n/\sum_{(a,t)\in s}n^{\mathrm{ref}}$;\ \
  $\bar W^{(K)}_s\gets1-\sum_{(a,t)\in s}\bar n/\sum_{(a,t)\in s}\bar n^{\mathrm{ref}}$\label{alg:w}
\EndFor
\State $D\gets$ mean of $\hat W^{(K)}_s-\bar W^{(K)}_s$ over all cells $(v,s)$;
test $D$ against permuted attempt orders\label{alg:test}
\For{$\pi\in\Pi$}
  \State replay $\pi$ on each pair's attempts in logged order; count
  truncations; report yield, precision, coverage against budget\label{alg:policy}
\EndFor
\end{algorithmic}
\end{algorithm}

Logging every attempt unconditionally makes each later analysis a replay of
one file, so only the logging pass and the judging of its attempts query a model. At $M=10$ the per-pair
solve-rate estimate $\hat p$ has a standard error up to 0.16, so we compare within difficulty strata cut on the other agents' attempts, because binning on the attempts being measured would select on a noisy outcome. Gold labels
$c$ serve only to measure, so no policy except \textsc{Oracle} (Section~\ref{sec:stopsel}) sees the gold label of the pair it serves.
Lines~\ref{alg:replay} to~\ref{alg:test} are the forfeiture test, which
Section~\ref{sec:planted} validates on planted logs.

\section{Experiments}
\label{sec:exp}
The evaluation has three parts. Section~\ref{sec:planted} validates the
forfeiture test of Algorithm~\ref{alg:assay} on planted logs, where the truth
is known. Sections~\ref{sec:setup} to~\ref{sec:stopsel} apply \textsc{Assay}
to 4,080 logged attempts by four LLM agents. On these logs we measure the
verifiers' two error rates (Section~\ref{sec:e2}) and test four results of
Section~\ref{sec:theory}. Two concern what a false accept does: forfeited
effort (Proposition~\ref{cor:withdraw} and Proposition~\ref{prop:regress};
Section~\ref{sec:e4}) and yield per attempt (Lemma~\ref{lem:wald};
Section~\ref{sec:yieldexp}). The other two concern where false accepts fall
(Section~\ref{sec:corr}; Section~\ref{sec:family}) and how to spend a budget, for one agent and for a team (Section~\ref{sec:alloc}; Section~\ref{sec:stopsel}).

\subsection{Validation on planted logs}
\label{sec:planted}
The test compares the forfeiture measured on a log with the value that
\eqref{eq:wk} predicts, and it rejects when the two differ
(Section~\ref{sec:e4} gives the details). Planted logs have the shape of our
data, four agents on 102 tasks with ten attempts each, but their attempts are
independent by construction. On such logs \eqref{eq:wk} holds, so a valid test
should reject only at its nominal rate of 5\%. The test rejects in 2 to 7\% of datasets in an independent re-implementation
and in 6 to 10\% in our released pipeline, which rules out gross
miscalibration; the pipeline over-rejects mildly under pair-level
heterogeneity (10 of 100, Wilson interval 5.5\% to 17.4\%), which makes
non-rejection on real logs conservative. The test also has power, because it rejects in at least
98\% of datasets in which the false-accept rate drifts across attempts by half
its size or more. A simpler test that pools rates across pairs before applying
\eqref{eq:wk} fails this validation. It rejects in at least 47\% of datasets
in which \eqref{eq:wk} holds (Appendix~A.5). Beyond the
test, the released harness checks every formal result of
Section~\ref{sec:theory} on planted logs (84 checks pass). Separate scripts
re-derive these results symbolically and numerically.

\subsection{Setup}
\label{sec:setup}
We use the 102 tasks of ScienceAgentBench \citep{chen2025scienceagentbench},
whose evaluator supplies the gold labels. On 38 tasks the gold label is an
executable check on the outputs. On the other 64, whose output is a figure,
the benchmark has GPT-4o score the figure against its reference
(GPT-4o-2024-05-13 in our logging pass). There a gold label is itself a model judgment. On 13 tasks the benchmark's reference solution fails its own grader; we keep them and also report results without them.

Four agents form a $2\times2$ design that crosses an open-weight backbone
(deepseek-v4-pro-0813) and a proprietary one (claude-sonnet-5) with two
scaffolds. The direct scaffold writes one program, while the self-debugging
scaffold also runs it and repairs it on error. Each agent makes $M=10$
attempts on each task, without stopping at an accept and at temperature 0.7.
This gives 408 agent--task pairs and 4,080
attempts, which Sections~\ref{sec:e2} to~\ref{sec:stopsel} replay. By the gold labels, 34\% of
these attempts are correct: 23\% and 30\% for DeepSeek with the direct and
self-debugging scaffolds, and 37\% and 45\% for Claude. 

We analyze five verifiers. Two are free and call no model. The execution check
$v_1$ accepts a program that runs to completion with exit code zero. The schema
check $v_2$ accepts one that writes the required output file with the declared
name, columns and types. It checks them against the task specification, never
against the reference output. Two are LLM judges, which see the task
instruction, the code and the produced output, never the benchmark's
reference, and share one prompt. The same-family judge $v_3$ comes from the solver's own
model and the cross-family judge $v_4$ from the other. 
Each judge returns a score from 0 to 100 at temperature 0 and accepts at 50 or
above. The composite $v_5=v_2\vee v_4$ accepts when either verifier does, and
it behaves almost exactly like $v_2$ (Table~\ref{tab:verifiers}). The design fixes the judges to the two solver
backbones, which differ in one capability: Claude reads the figure an attempt
produces, whereas DeepSeek-V4-Pro reads only text. A verifier is a model
together with what it sees, so we treat the input as a design variable and
judge every attempt twice. Under full input (FI) each judge sees everything it
can read, which is how either would be deployed. Under identical input (F)
figures are named but not shown, so both judges see the same evidence, as a
comparison between them requires. We report FI unless stated otherwise, and
the tests of Sections~\ref{sec:e4} and~\ref{sec:yieldexp} reach the same verdicts under F.

Every experiment below applies Algorithm~\ref{alg:assay} to these logged
attempts. The tasks come from 30 source repositories, so
every confidence interval is a 95\% cluster bootstrap over repositories. Two
experiments compare a replay in the logged attempt order with replays in
random order. For these we also report a \emph{null interval}, the 95\%
interval of the statistic over random orders of each pair's attempts. Of the
tests below, the forfeiture test of Section~\ref{sec:e4} is the primary one.
The five secondary tests (regressivity, yield per attempt, allocation, regime
and family) are Holm-corrected (Appendix~A.8).

\subsection{Verifier error rates}
\label{sec:e2}

\begin{table}[t]
\centering\small
\begin{threeparttable}
\caption{Verifier error rates and scaffold effects under full judge input (FI).}
\label{tab:verifiers}
\begin{tabular*}{\columnwidth}{@{\extracolsep{\fill}}lcccc@{}}
\toprule
\multicolumn{5}{@{}l}{\textbf{A. Verifier error rates}}\\
\addlinespace[1pt]
Verifier & $\hat\eta$ & $\hat\alpha$ & margin [95\% CI] & tokens \\
\midrule
\multicolumn{5}{@{}l}{\emph{No model call}}\\
$v_1$ executes             & 1.00 & 0.72 & 0.28 [0.20, 0.36] & 0 \\
$v_2$ schema valid         & 1.00 & 0.71 & 0.29 [0.21, 0.38] & 0 \\
\addlinespace
\multicolumn{5}{@{}l}{\emph{One judge call per attempt}}\\
$v_3$ same-family judge    & 0.83 & 0.47 & 0.36 [0.24, 0.47] & 3,246 \\
$v_4$ cross-family judge   & 0.83 & 0.43 & 0.40 [0.27, 0.51] & 3,211 \\
$v_5$ schema $\vee$ cross-family & 1.00 & 0.72 & 0.28 [0.21, 0.37] & 3,217 \\
\bottomrule
\end{tabular*}
\vspace{0.7ex}
\begin{tabular*}{\columnwidth}{@{\extracolsep{\fill}}lcc@{}}
\toprule
\multicolumn{3}{@{}l}{\textbf{B. Scaffold effect: self-debugging $-$ direct}}\\
\addlinespace[1pt]
Judge / solver & $\Delta\hat\eta$ & $\Delta\hat\alpha$ [95\% CI] \\
\midrule
DeepSeek / DeepSeek & $-0.01$ & $+0.17$ [0.11, 0.24] \\
DeepSeek / Claude   & $-0.03$ & $+0.08$ [0.04, 0.12] \\
Claude / Claude     & $+0.03$ & $+0.07$ [0.03, 0.11] \\
Claude / DeepSeek   & $+0.02$ & $+0.09$ [0.04, 0.14] \\
\bottomrule
\end{tabular*}
\begin{tablenotes}[flushleft]\footnotesize
\item $\hat\eta$ is sensitivity; $\hat\alpha$ is the false-accept rate; margin is $\hat\eta-\hat\alpha$. Intervals cluster-bootstrap 30 repositories. Tokens are means per attempt. Panel B compares matched tasks with judge and solver backbone fixed; Appendix~A.8 reports the remaining intervals.
\end{tablenotes}
\end{threeparttable}
\end{table}

We first estimate each verifier's sensitivity
$\hat\eta$ and false-accept rate $\hat\alpha$ on the logged attempts,
against the gold labels (Table~\ref{tab:verifiers}). A verifier carries information only if its margin
$\hat\eta-\hat\alpha$ is positive, so we expect every margin to exceed zero.

Our first observation is that every verifier is informative, yet each accepts
a large share of wrong attempts (Table~\ref{tab:verifiers}). Every margin
excludes zero. The free verifiers accept every correct attempt and most wrong ones. On the other hand, the LLM judges are stricter but still accept almost half of the
wrong attempts, at about \$0.005 per call. Both $\hat\eta$ and $\hat\alpha$ largely transfer
across the benchmark's four disciplines. Estimating each on three disciplines, we find that it falls inside
the held-out discipline's interval in every case for the free verifiers and in
13 of 16 cases for the judges (the three misses are at most 0.05).

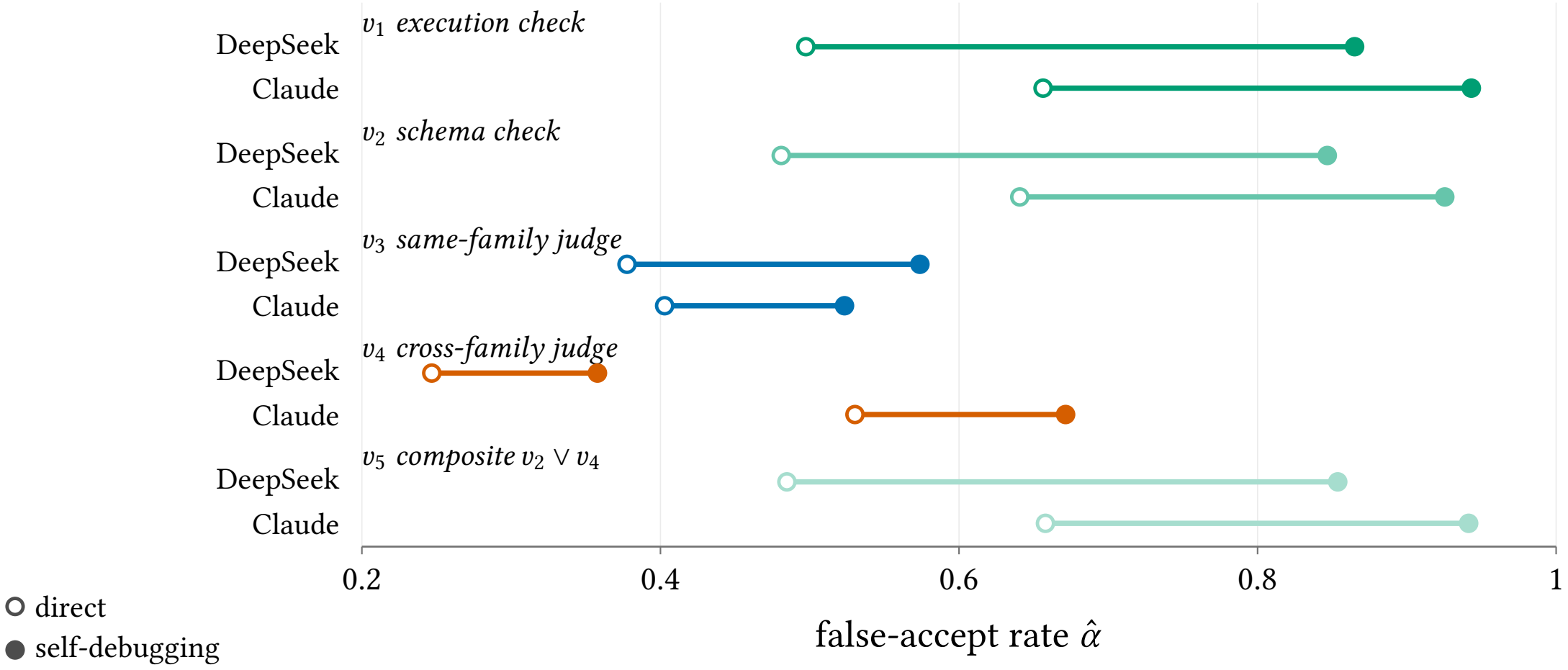
\begin{figure}[t]
\centering
\begin{tikzpicture}
\begin{axis}[scale only axis, width=0.72\columnwidth, height=5.0cm,
  xmin=0.2, xmax=1.0, ymin=-9.65, ymax=0.85,
  xtick={0.2,0.4,0.6,0.8,1.0}, xlabel={false-accept rate $\hat\alpha$},
  ytick={0.00,-0.80,-2.10,-2.90,-4.20,-5.00,-6.30,-7.10,-8.40,-9.20}, yticklabels={DeepSeek,Claude,DeepSeek,Claude,DeepSeek,Claude,DeepSeek,Claude,DeepSeek,Claude},
  y tick label style={font=\scriptsize}, x tick label style={font=\footnotesize}, label style={font=\small},
  axis x line*=bottom, axis y line*=left, y axis line style={draw=none}, ytick style={draw=none},
  xmajorgrids, grid style={black!8, line width=0.3pt},
  tick align=outside, major tick length=2pt, tick style={black!55, line width=0.4pt},
  axis line style={-, black!55, line width=0.5pt}, clip=false]
\node[font=\scriptsize\itshape, anchor=west, inner sep=0pt] at (axis cs:0.2,0.45) {$v_1$ execution check};
\node[font=\scriptsize\itshape, anchor=west, inner sep=0pt] at (axis cs:0.2,-1.65) {$v_2$ schema check};
\node[font=\scriptsize\itshape, anchor=west, inner sep=0pt] at (axis cs:0.2,-3.75) {$v_3$ same-family judge};
\node[font=\scriptsize\itshape, anchor=west, inner sep=0pt] at (axis cs:0.2,-5.85) {$v_4$ cross-family judge};
\node[font=\scriptsize\itshape, anchor=west, inner sep=0pt] at (axis cs:0.2,-7.95) {$v_5$ composite $v_2\vee v_4$};
\draw[okgreen, line width=1.4pt] (axis cs:0.4974,0.00) -- (axis cs:0.8650,0.00);
\draw[okgreen, line width=1.4pt] (axis cs:0.6563,-0.80) -- (axis cs:0.9432,-0.80);
\draw[okgreen!60, line width=1.4pt] (axis cs:0.4809,-2.10) -- (axis cs:0.8467,-2.10);
\draw[okgreen!60, line width=1.4pt] (axis cs:0.6407,-2.90) -- (axis cs:0.9254,-2.90);
\draw[okblue, line width=1.4pt] (axis cs:0.3776,-4.20) -- (axis cs:0.5738,-4.20);
\draw[okblue, line width=1.4pt] (axis cs:0.4028,-5.00) -- (axis cs:0.5233,-5.00);
\draw[okverm, line width=1.4pt] (axis cs:0.2468,-6.30) -- (axis cs:0.3578,-6.30);
\draw[okverm, line width=1.4pt] (axis cs:0.5303,-7.10) -- (axis cs:0.6714,-7.10);
\draw[okgreen!35, line width=1.4pt] (axis cs:0.4847,-8.40) -- (axis cs:0.8537,-8.40);
\draw[okgreen!35, line width=1.4pt] (axis cs:0.6579,-9.20) -- (axis cs:0.9414,-9.20);
\filldraw[draw=okgreen, fill=white, line width=0.9pt] (axis cs:0.4974,0.00) circle (2.1pt); \filldraw[draw=okgreen, fill=okgreen, line width=0.9pt] (axis cs:0.8650,0.00) circle (2.1pt);
\filldraw[draw=okgreen, fill=white, line width=0.9pt] (axis cs:0.6563,-0.80) circle (2.1pt); \filldraw[draw=okgreen, fill=okgreen, line width=0.9pt] (axis cs:0.9432,-0.80) circle (2.1pt);
\filldraw[draw=okgreen!60, fill=white, line width=0.9pt] (axis cs:0.4809,-2.10) circle (2.1pt); \filldraw[draw=okgreen!60, fill=okgreen!60, line width=0.9pt] (axis cs:0.8467,-2.10) circle (2.1pt);
\filldraw[draw=okgreen!60, fill=white, line width=0.9pt] (axis cs:0.6407,-2.90) circle (2.1pt); \filldraw[draw=okgreen!60, fill=okgreen!60, line width=0.9pt] (axis cs:0.9254,-2.90) circle (2.1pt);
\filldraw[draw=okblue, fill=white, line width=0.9pt] (axis cs:0.3776,-4.20) circle (2.1pt); \filldraw[draw=okblue, fill=okblue, line width=0.9pt] (axis cs:0.5738,-4.20) circle (2.1pt);
\filldraw[draw=okblue, fill=white, line width=0.9pt] (axis cs:0.4028,-5.00) circle (2.1pt); \filldraw[draw=okblue, fill=okblue, line width=0.9pt] (axis cs:0.5233,-5.00) circle (2.1pt);
\filldraw[draw=okverm, fill=white, line width=0.9pt] (axis cs:0.2468,-6.30) circle (2.1pt); \filldraw[draw=okverm, fill=okverm, line width=0.9pt] (axis cs:0.3578,-6.30) circle (2.1pt);
\filldraw[draw=okverm, fill=white, line width=0.9pt] (axis cs:0.5303,-7.10) circle (2.1pt); \filldraw[draw=okverm, fill=okverm, line width=0.9pt] (axis cs:0.6714,-7.10) circle (2.1pt);
\filldraw[draw=okgreen!35, fill=white, line width=0.9pt] (axis cs:0.4847,-8.40) circle (2.1pt); \filldraw[draw=okgreen!35, fill=okgreen!35, line width=0.9pt] (axis cs:0.8537,-8.40) circle (2.1pt);
\filldraw[draw=okgreen!35, fill=white, line width=0.9pt] (axis cs:0.6579,-9.20) circle (2.1pt); \filldraw[draw=okgreen!35, fill=okgreen!35, line width=0.9pt] (axis cs:0.9414,-9.20) circle (2.1pt);
\filldraw[draw=black!70, fill=white, line width=0.9pt] ([xshift=3pt]rel axis cs:-0.30,-0.11) circle (2.1pt);
\node[font=\scriptsize, anchor=west, inner sep=1pt] at ([xshift=7pt]rel axis cs:-0.30,-0.11) {direct};
\filldraw[draw=black!70, fill=black!70, line width=0.9pt] ([xshift=3pt]rel axis cs:-0.30,-0.19) circle (2.1pt);
\node[font=\scriptsize, anchor=west, inner sep=1pt] at ([xshift=7pt]rel axis cs:-0.30,-0.19) {self-debugging};
\end{axis}
\end{tikzpicture}
\caption{Each agent's false-accept rate under the five verifiers (judge input FI).
Table~\ref{tab:verifiers}B gives the paired contrasts on the same tasks.}
\Description{A dot plot with ten rows, two for each of five verifiers (v1 execution check, v2 schema check, v3 same-family judge, v4 cross-family judge, v5 composite of v2 and v4), one row per solver backbone (DeepSeek, Claude). Each row joins an open circle, the direct agent's false-accept rate, to a filled circle, the self-debugging agent's, on an axis from 0.2 to 1. In every row the filled circle lies to the right: for v1 from 0.50 to 0.86 and from 0.66 to 0.94; for v2 from 0.48 to 0.85 and from 0.64 to 0.93; for v3 from 0.38 to 0.57 and from 0.40 to 0.52; for v4 from 0.25 to 0.36 and from 0.53 to 0.67; for v5 from 0.48 to 0.85 and from 0.66 to 0.94.}
\label{fig:scaffold}
\end{figure}

Our second observation is that the rates do not transfer across agents, and
the difference runs in one direction. With the judge model and the backbone
held fixed, the judges accept the self-debugging agent's wrong attempts more
often than the direct agent's, by 0.07 to 0.17, while their acceptance of
correct attempts barely moves (Table~\ref{tab:verifiers}, panel B;
Figure~\ref{fig:scaffold}). This increase reflects a different mix of wrong
attempts. Self-debugging raises the
share of wrong attempts that write the required output, and among those
attempts the judges accept its work no more often (Appendix~A.8). We thus find no sign that repair
makes wrong work look right. Repair instead appears to change which wrong
attempts reach the judge, so a judge's rates cannot be carried from one agent
to another.

The same results hold on the 38 non-figure tasks with executable gold checks,
where F and FI coincide: judges accept 55--58\% of correct attempts and
26--28\% of wrong attempts, and all four scaffold contrasts remain positive.
Gold labels are
noisy on the other tasks as well, since a manual review of twenty counted
false accepts found five disputable (Appendix~A.8).

Our third observation is that what a judge sees matters. On figure attempts,
showing Claude the image lowers its false-accept rate from 0.74 to 0.60
(Appendix~A.8).

\subsection{Forfeited effort}
\label{sec:e4}
This experiment measures forfeited effort on the logs, checks that the prediction of Proposition~\ref{cor:withdraw} describes them, and tests the regressivity of Proposition~\ref{prop:regress}. For each pair $(a,t)$ we replay stop-and-ship
at $K=10$ on its ten logged attempts (Algorithm~\ref{alg:assay}). Under the
verifier the replay consumes $n_{a,t}=\tau_K(d^v_{a,t})$ attempts. Under the
reference verifier, which accepts an attempt only if the verifier accepts it
and it is correct, it consumes $n^{\mathrm{ref}}_{a,t}=\tau_K(d^v_{a,t}\wedge
c_{a,t})$. Measured forfeiture over a set $P$ of pairs, all of a verifier's
pairs here and one stratum in the test below, is
\begin{equation}\label{eq:what}
\hat W^{(K)}=1-\frac{\sum_{(a,t)\in P} n_{a,t}}{\sum_{(a,t)\in P} n^{\mathrm{ref}}_{a,t}}.
\end{equation}
On the 404 pairs with every verdict (four lack one judge verdict), forfeiture is large: it is 0.44 [0.35, 0.53] for the same-family judge, 0.40 [0.33, 0.48] for the cross-family judge
and 0.66 [0.58, 0.73] for the execution check.
Much of it falls on the 182 pairs with no correct attempt in ten, where the reference spends all ten; they hold 71\% of the
same-family judge's reference attempts. On the 222 pairs with a correct
attempt, forfeiture is 0.28 [0.18, 0.41], 0.27 [0.17, 0.41] and 0.46 [0.38,
0.53] for the two judges and the execution check, each within 0.02 of its
prediction.

If the proposition describes the logs, measured forfeiture should equal its
prediction. The prediction is the finite-sample form of \eqref{eq:wk}: the
same replay, averaged over all orders of each pair's ten attempts. Measured and
predicted forfeiture can therefore differ only if attempt order matters, which
Assumption~\ref{a:iid} rules out. The test is therefore a check of
Assumption~\ref{a:iid} on our logs, not independent evidence for
Proposition~\ref{cor:withdraw}. We compare them in 25 cells, five verifiers by five difficulty strata, which are cut on the other agents' success on the
task. The mean difference is $+0.002$, inside its null interval; the same holds for each verifier separately and for the slope of measured on predicted forfeiture across cells (Appendix~A.8). A trend
test over
attempt index likewise finds no detectable trend in correctness ($p=0.31$). We
thus find no order effect in the logged attempts. The test cannot, however,
detect departures from Assumption~\ref{a:iid} that leave attempt order
exchangeable.

\begin{figure}[b]
\centering
\begin{tikzpicture}[
  /pgfplots/panel/.style={scale only axis, width=2.13cm, height=2.9cm,
    xmin=-0.04, xmax=1.0, ymin=0, ymax=1.0,
    xtick={0,0.5,1}, xticklabels={0,0.5,1}, ytick={0,0.25,0.5,0.75,1},
    axis lines=left, axis line style={-, black!55, line width=0.5pt},
    tick align=outside, major tick length=2pt, tick style={black!55, line width=0.4pt},
    tick label style={font=\footnotesize}, label style={font=\small},
    title style={font=\footnotesize, yshift=-4pt},
    ymajorgrids, grid style={black!10, line width=0.3pt}, clip=false}]
\begin{axis}[panel, name=p0, ylabel={forfeited fraction $\hat W^{(10)}$}, title={$v_1$ executes}]
\addplot[okverm, line width=0.9pt, mark=*, mark size=1.3pt,
  mark options={fill=white, draw=okverm, line width=0.6pt}]
  coordinates {(0.0049,0.8260) (0.0741,0.7601) (0.2346,0.4931) (0.6222,0.4286) (0.7638,0.1915)};
\addplot[only marks, mark=*, mark size=1.5pt, black!85,
  mark options={fill=black!85, draw=white, line width=0.3pt},
  error bars/.cd, y dir=both, y explicit,
  error bar style={black!70, line width=0.5pt}, error mark options={rotate=90, mark size=1.2pt, black!70}]
  coordinates {(0.0049,0.8266) -= (0,0.0505) += (0,0.0443) (0.0741,0.7588) -= (0,0.1001) += (0,0.0912) (0.2346,0.5088) -= (0,0.1502) += (0,0.1540) (0.6222,0.3980) -= (0,0.1620) += (0,0.1315) (0.7638,0.2252) -= (0,0.1809) += (0,0.1992)};
\end{axis}
\begin{axis}[panel, name=p1, at={(p0.south east)}, xshift=2.5mm, anchor=south west, yticklabels={}, xlabel={stratum solve rate $\hat p$}, title={$v_3$ same-family}]
\addplot[okverm, line width=0.9pt, mark=*, mark size=1.3pt,
  mark options={fill=white, draw=okverm, line width=0.6pt}]
  coordinates {(0.0049,0.5462) (0.0741,0.5432) (0.2346,0.3956) (0.6222,0.2169) (0.7638,0.1063)};
\addplot[only marks, mark=*, mark size=1.5pt, black!85,
  mark options={fill=black!85, draw=white, line width=0.3pt},
  error bars/.cd, y dir=both, y explicit,
  error bar style={black!70, line width=0.5pt}, error mark options={rotate=90, mark size=1.2pt, black!70}]
  coordinates {(0.0049,0.5576) -= (0,0.0825) += (0,0.0980) (0.0741,0.5429) -= (0,0.1320) += (0,0.1426) (0.2346,0.3974) -= (0,0.1626) += (0,0.1828) (0.6222,0.1937) -= (0,0.1152) += (0,0.1600) (0.7638,0.1105) -= (0,0.0790) += (0,0.1290)};
\end{axis}
\begin{axis}[panel, name=p2, at={(p1.south east)}, xshift=2.5mm, anchor=south west, yticklabels={}, title={$v_4$ cross-family}]
\addplot[okverm, line width=0.9pt, mark=*, mark size=1.3pt,
  mark options={fill=white, draw=okverm, line width=0.6pt}]
  coordinates {(0.0049,0.5031) (0.0741,0.5418) (0.2346,0.3161) (0.6222,0.1818) (0.7638,0.1081)};
\addplot[only marks, mark=*, mark size=1.5pt, black!85,
  mark options={fill=black!85, draw=white, line width=0.3pt},
  error bars/.cd, y dir=both, y explicit,
  error bar style={black!70, line width=0.5pt}, error mark options={rotate=90, mark size=1.2pt, black!70}]
  coordinates {(0.0049,0.4981) -= (0,0.0711) += (0,0.0868) (0.0741,0.5427) -= (0,0.1372) += (0,0.1423) (0.2346,0.3314) -= (0,0.1524) += (0,0.1843) (0.6222,0.1562) -= (0,0.1099) += (0,0.1703) (0.7638,0.1042) -= (0,0.0739) += (0,0.0785)};
\end{axis}
\begin{scope}[shift={(p2.north east)}, font=\scriptsize]
  \fill[black!85] (-1.62,-0.17) circle (1.5pt);
  \draw[black!70, line width=0.5pt] (-1.62,-0.27) -- (-1.62,-0.07);
  \node[anchor=west, inner sep=1pt] at (-1.52,-0.17) {measured};
  \draw[okverm, line width=0.9pt] (-1.75,-0.45) -- (-1.49,-0.45);
  \draw[okverm, fill=white, line width=0.6pt] (-1.62,-0.45) circle (1.3pt);
  \node[anchor=west, inner sep=1pt] at (-1.44,-0.45) {predicted};
\end{scope}
\end{tikzpicture}
\caption{Forfeited fraction at $K=10$ (judge input FI) in five difficulty
strata; $x$ is the stratum's mean own solve rate; strata are cut on the
other agents' solve rate. Filled: measured, with 95\%
repository-bootstrap intervals; open: predicted by the finite-sample form of \eqref{eq:wk}
(Section~\ref{sec:e4}).
Appendix~A.8 gives all values.}
\Description{Three small panels side by side, one per verifier: v1 executes, v3 same-family judge, v4 cross-family judge. Each plots forfeited fraction from 0 to 1 against the stratum solve rate from 0 to 1 for five difficulty strata. Black dots with vertical 95 percent interval bars are measured values; an orange line through open circles is the prediction. In every panel the line passes through or next to the dots and inside every bar, and both fall from left to right: for v1 from about 0.83 to 0.23, for the judges from about 0.5 to 0.1.}
\label{fig:strata}
\end{figure}
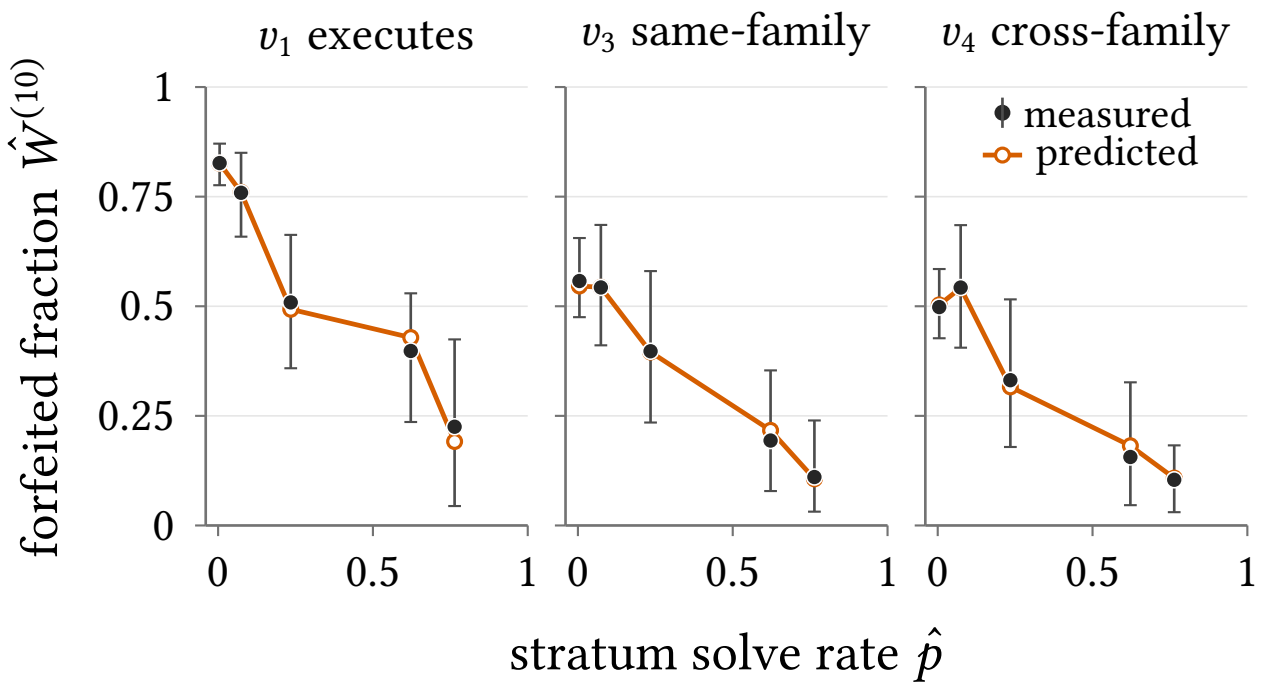

Proposition~\ref{prop:regress} predicts that forfeiture is regressive, that
is, larger on harder tasks. To test this, we measure forfeiture in each of the
five difficulty strata. Forfeiture is regressive for all five verifiers, and
Figure~\ref{fig:strata} plots three of them. Under the same-family judge, for
example, the hardest fifth of pairs forfeits 0.56 of its attempts and the
easiest fifth 0.11. For the three plotted verifiers, the slope of forfeiture on
the solve rate also agrees with its prediction. For the same-family judge it is $-0.60$ against $-0.58$ predicted.

By Remark~\ref{rem:cap}, the limiting form \eqref{eq:winf} overstates
forfeiture under a cap, and here we measure by how much. At caps of 3, 5 and 10
the finite-cap form \eqref{eq:wk} stays inside its null interval, whereas the
limiting form overstates forfeiture by 0.13 to 0.28. A report under a cap therefore needs the finite-cap
form.

The forfeiture test gives the same result when any one verifier or any one
agent is left out. The forfeiture, regressivity and cap results are also
unchanged under identical judge input and without the 13 reference-fail tasks (Appendix~A.8).

\subsection{Yield per attempt}
\label{sec:yieldexp}
Lemma~\ref{lem:wald} predicts that each attempt on a pair ships a correct
result at the pair's yield rate $p_t\eta_t$, independent of $\alpha_t$.
Like Proposition~\ref{cor:withdraw}, the lemma is a theorem under
Assumption~\ref{a:iid}, so we test it in the same way. We compare the rate of
correct shipments per attempt in the logged order with the same rate under
random attempt orders. For the same-family judge the logged-order rate is
0.100, inside its null interval [0.094, 0.107] ($p=0.97$), and the cross-family
judge gives the same decision. Across five strata of $\hat\alpha$, the ratio
of the logged-order rate to the random-order rate stays between 0.94 and 1.07,
and a trend test across the strata does not reject (Appendix~A.5). The
logged-order rate also stays within 2.5\% of its random-order value at judge
thresholds of 10, 30, 50, 70 and 90, which give different false-accept rates
(Appendix~A.8). The logged attempts are thus consistent with the lemma.

\subsection{Where false accepts fall}
\label{sec:family}
By Section~\ref{sec:corr}, a verifier's cost depends on where its false accepts
fall. Concentrating them on the tasks the solver fails lowers pooled precision
and widens the gap between hardest-task and easiest-task forfeiture, relative
to a constant rate. A judge built on the
solver's own model might behave this way. Prior work makes this plausible,
since verification pays off less as solver and verifier grow similar
\citep{lu2025verification} and LLM judges favor models similar to themselves \citep{goel2025great} and their
own generations \citep{zheng2023judging,panickssery2024llm}. We therefore compare the same-family and cross-family
judges under identical input (F), so that both see the same evidence. Their
mean rates are then close (false-accept rates of 0.49 and 0.47, sensitivities
of 0.82 and 0.83). For each judge we correlate, across pairs, the pair's
false-accept rate with its difficulty $1-\hat p$.

We observe no detectable difference between the two judges. The correlation is $-0.20$
[$-0.32$, $-0.06$] for the same-family judge and $-0.14$ [$-0.26$, $-0.02$] for
the cross-family judge, and their difference is $-0.06$ [$-0.17$, $0.04$].
Weighting each pair by its number of wrong attempts, so that pairs whose rate
rests on one or two attempts count less, gives $-0.13$ [$-0.25$, $-0.01$] and
$-0.12$ [$-0.23$, $-0.02$], and a difference of $-0.01$ [$-0.07$, $0.06$]. The
difference in attempt-pooled precision is also indistinguishable from zero,
$-0.012$ [$-0.030$, $0.007$]. Finally, when both models judge the same attempts,
neither accepts detectably more of its own family's wrong attempts than the
other does ($+0.011$ [$-0.060$, $0.071$]). This third comparison isolates
own-family leniency. Each model is the same-family judge for one backbone and
the cross-family judge for the other, so a model that is simply more lenient
moves both rows alike. None of the three comparisons shows a difference on the
38 tasks without a figure. The first two also show none when the judges' mean
false-accept rates are matched by threshold (Appendix~A.8).

\setlength{\textfloatsep}{10pt plus 2pt minus 2pt}
\begin{table}[t]
\centering\small
\begin{threeparttable}
\caption{Stop-and-ship against best-of-$n$ selection at matched expected
attempts (3.5 per pair), same-family judge.}
\label{tab:regimes}
\setlength{\tabcolsep}{4pt}
\begin{tabular}{@{}lcccc@{}}
\toprule
Regime & yield & prec. & $\Delta$ yield & $\Delta$ prec. \\
\midrule
Stop-and-ship         & 0.351 & 0.449 & --         & --         \\
\addlinespace
Selection, always     & 0.373 & 0.373 & $+0.022$   & $-0.076$   \\
                      &       &       & {\footnotesize[$-0.011$, 0.063]} & {\footnotesize[$-0.109$, $-0.043$]} \\
\addlinespace
Selection, threshold  & 0.327 & 0.455 & $-0.024$   & $+0.006$   \\
                      &       &       & {\footnotesize[$-0.035$, $-0.013$]} & {\footnotesize[$-0.008$, 0.020]} \\
\bottomrule
\end{tabular}
\begin{tablenotes}[flushleft]\small
\item Yield: share of pairs that ship a correct artifact; prec.: share of
shipments that are correct. $\Delta$: selection minus stop-and-ship, 95\%
repository-bootstrap CI. Threshold: ships only if the top score clears the
judge's threshold.
\end{tablenotes}
\end{threeparttable}
\end{table}

\begin{table}[t]
\centering\small
\begin{threeparttable}
\caption{Allocation at three attempts per pair (1,224 attempts), same-family
judge. A: each agent--task pair ships on its own. B: the four agents share each
task, which ships once. Serving pairs until they close recovers most of the gap to \textsc{Oracle}; the label-free ranking adds little.}
\label{tab:policies}
\begin{tabular}{@{}lccccc@{}}
\toprule
Policy & yield & prec. & cov. & \begin{tabular}[b]{@{}c@{}}$\Delta$ yield\\{}[95\% CI]\end{tabular} & spent \\
\midrule
\multicolumn{6}{@{}l}{\emph{A: pairs ship separately (408 pairs)}}\\
\textsc{Uniform}  & 132 & 0.455 & 0.711 & --                  & 730 \\
\textsc{Adaptive} & 117 & 0.483 & 0.593 & $-15$ [$-26$, $-4$] & 904 \\
\textsc{Rotation} & 141 & 0.450 & 0.767 & $+9$ [4, 14]        & 1,224 \\
\textsc{Index}    & 143 & 0.451 & 0.777 & $+11$ [5, 18]       & 1,224 \\
\textsc{Oracle}   & 145 & 0.466 & 0.762 & $+13$ [6, 22]       & 1,224 \\
\midrule
\multicolumn{6}{@{}l}{\emph{B: agents share each task (102 tasks)}}\\
\textsc{Uniform}  & 42 & 0.472 & 0.873 & --                  & 358 \\
\textsc{Rotation} & 45 & 0.474 & 0.931 & $+3$ [0, 8]         & 637 \\
\textsc{Index}    & 41 & 0.432 & 0.931 & $-1$ [$-8$, 6]      & 561 \\
\textsc{Oracle}   & 56 & 0.589 & 0.931 & $+14$ [8, 21]       & 602 \\
\bottomrule
\end{tabular}
\begin{tablenotes}[flushleft]\small
\item \textsc{Uniform}: cap of three per pair, the benchmark protocol.
\textsc{Adaptive}: cap $\propto1/\max(\hat q,0.02)$. \textsc{Rotation}: round robin, cap 10 (the log).
\textsc{Index}: descending $\hat q$; in A its prior uses other agents' logged
attempts on the same task, in B it uses none. \textsc{Oracle}: descending true $r$.
Yield: correct shipments; prec.: share of shipments that are
correct; cov.: share of pairs (A) or tasks (B) that ship; spent: attempts used.
$\Delta$ vs \textsc{Uniform}, repository bootstrap (4,000 draws), one replay in
logged order. In A, 0, 9, 8, 16 and 17\% of pairs run out of their ten logged
attempts while served; their budget passes on.
\end{tablenotes}
\end{threeparttable}
\end{table}

With one model per family, we detect no sign that a same-family judge shares
its solver's blind spots. Both correlations are negative: if anything, both judges' false
accepts gather on the tasks the solver does well. The cross-family
correlation, however, is not significant without the 13 reference-fail tasks. By Section~\ref{sec:corr}, such a
pattern, if monotone, cannot lower pooled precision or widen the gap between
hardest-task and easiest-task forfeiture relative to a constant false-accept
rate. Proposition~\ref{prop:corrA} assumes a monotone pattern, and correlations of $-0.20$ and $-0.14$ indicate a direction rather than guarantee one. Such a
pattern is therefore unlikely to explain the regressivity measured in Section~\ref{sec:e4}. Our result differs from the
cross-family advantage reported for rejection sampling on reasoning benchmarks
\citep{lu2025verification}, a setting that differs in task, quantity and
scale. It fits the finding that shared difficulty dominates
model lineage in how agents' errors correlate \citep{auditfleet2026}.

\subsection{Regimes and budget allocation}
\label{sec:stopsel}
Best-of-$n$ selection is the common alternative to stop-and-ship: it
spends a fixed number of attempts per task and ships the top-ranked result. We
first test whether the two regimes ship different things at the same cost. We
expect them to differ, because selection spends its attempts whatever the
verifier says, whereas stop-and-ship spends them only until the first accept.
To compare them, we match expected attempts (3.5 per pair, mixing best-of-3
and best-of-4, with a cap of ten) and rank selection by the judge's score.
Selection that always ships gains no detectable yield but loses 0.076 in
precision, and selection that ships only above the threshold keeps precision
but loses 0.024 in yield (Table~\ref{tab:regimes}). Selection therefore does not beat stop-and-ship on both. The cross-family judge and caps of
2, 3 and 5 attempts give the same pattern (Appendix~A.8).

We then test where a budget should go. Section~\ref{sec:alloc} derives that,
with known rates, serving pairs in descending yield rate is optimal. It also
derives that ranking by the close rate gives the same order without labels,
when a verifier's rates do not vary across tasks. To see how much of the
optimum this label-free ranking recovers, we replay five policies at a budget of three
attempts per pair (Table~\ref{tab:policies}). \textsc{Uniform} caps every pair
at three attempts, as benchmarks do, \textsc{Adaptive} gives harder pairs larger caps, and \textsc{Rotation} serves the open pairs in turn, up to the ten
logged attempts per pair. \textsc{Index} serves pairs in descending close rate $\hat q$,
estimated from the other agents' attempts and never from the replayed ones.
\textsc{Oracle} serves them in descending true yield rate. \textsc{Index}
ships 11 more correct artifacts than \textsc{Uniform} and comes within two of
\textsc{Oracle}, whereas \textsc{Adaptive} ships fewer than \textsc{Uniform} (Table~\ref{tab:policies}). \textsc{Uniform}, however,
leaves 494 of 1,224 attempts unspent. \textsc{Rotation}, which is \textsc{Uniform} with its leftover attempts served the
same way, comes within two of \textsc{Index}, so the ranking itself adds $+2$
[$-1$, 8]. Most of the gain therefore appears to come from spending the budget, not from the ranking. The
gain of \textsc{Index} persists for an online version of \textsc{Index} and under
the cross-family judge ($+18$ [8, 26]). It also persists under dollar budgets
($+9$ and $+16$ for the two judges). A split variant, which ranks each pair on half of its attempts and replays the other half so that no attempt informs its own rank, keeps the gain ($+6.5$ [2.5, 11.5] over \textsc{Uniform} at three attempts). False accepts also cost correct shipments at this budget: replayed with the reference verifier and the same rankings, \textsc{Uniform} would ship 27 [15, 42] more correct artifacts and \textsc{Rotation} 26 [9, 44]. Appendix~A.8 gives every variant and policy.

When the four agents share each task, an accept by any of them closes the task
for all four, and the task ships once (Table~\ref{tab:policies}, panel B).
\textsc{Uniform} then ships a correct artifact for 42 of the 102 tasks after
only 358 attempts, and no label-free policy does detectably better. Without
false accepts, \textsc{Uniform}, \textsc{Rotation} and \textsc{Index} would ship 15 to 22
more correct artifacts, 26 to 35\% of what they could ship (Appendix~A.8).

\section{Related Work}
\label{sec:related}
Within a single query,
an imperfect verifier caps what resampling can achieve, and false positives
are likelier on the harder tasks left after the first attempts
\citep{stroebl2024limits}. \citet{rocnreroll2025} characterize best-of-$n$ and
rejection sampling, which samples until the verifier accepts, through the
verifier's ROC curve; for a binary verifier their unlimited-compute limit is the
shipment precision in \eqref{eq:winf}, and we claim no priority for it. NOVA
\citep{avestimehr2026nova} models generate--verify--accumulate loops, the batch analogue of
Lemma~\ref{lem:wald}, but verifies every candidate, so a false positive cannot
consume budget. Other work decides when to stop: under an exact but costly verifier
\citep{adap2026}, when another sample no longer pays for itself
\citep{beacon2025}, or when a noisy verify--repair loop should commit, where
stopping reliability depends on the verifier's discrimination
\citep{vrrstop2026} much as ours depends on the margin $\eta-\alpha$.  None of
these analyses asks where, under a shared budget,
the attempts a false accept leaves unspent go, which tasks give them
up, or how the answer changes at a finite cap; Proposition~\ref{cor:withdraw} and
Proposition~\ref{prop:regress} answer those questions.

Imperfect verification has been
measured for unit tests \citep{stroebl2024limits} and for LLM judges of agent
success, which barely tell an agent's false claims of completion from true ones
\citep{falsesuccess2026}.  A judge's
sensitivity and specificity can debias its scores, a Rogan--Gladen
correction \citep{rogan1978prevalence,judgereport2025}. We add both error rates of the verifiers a scientific coding agent stops on,
measured on a scientific coding benchmark, their dependence on the agent that
produced the work (Section~\ref{sec:e2}), and a test of the family question for
false accepts (Section~\ref{sec:family}).

Agent evaluation should control
for cost, since calling the model again can beat a complex agent
\citep{kapoor2025agents}, and on long-horizon tasks the harness around a model can matter more than the
choice among comparably capable models \citep{harness2026}; Section~\ref{sec:e2} shows that it can also change a
verifier's false-accept rate. Inference budget has been allocated across queries as a
bandit problem \citep{dynscaling2025} and spent per prompt by difficulty at a
fixed budget per prompt \citep{snell2024scaling}. Allocating a human audit budget across an agent fleet is
the complementary problem of checking work after the fact
\citep{auditfleet2026}, and act-or-defer rules decide when a multi-agent
deliberation is reliable enough to act on \citep{actordefer2026}. Our
allocation program (Appendix~A.1) is a fractional knapsack, for which we claim no novelty, and serving the most
promising option first dates to optimal search \citep{simon1975optimal}; the regime adds that a task's capacity is set by the verifier's
false-accept rate.

Task verification is one
of three failure categories in a taxonomy of multi-agent LLM systems
\citep{cemri2025why}, and failure attribution asks which agent caused a failed
run \citep{whoandwhen2025,elephant2026}. We price one verification failure,
the false accept, in the budget of the whole team. Structurally the setting is
time-extended single-task allocation \citep{gerkey2004taxonomy} with no
dependencies between tasks in the taxonomy of \citet{korsah2013taxonomy}; what
is unusual is that the team never observes a task's utility, only its own
verifier's signal. The stopping decision is metareasoning
\citep{russell1991metareasoning,hansen2001monitoring} whose value-of-continuing
estimate comes from a fallible agent, and self-correction without external
ground truth can break more than it fixes \citep{huang2024selfcorrect}. \textsc{Assay}'s replay of logged attempts follows offline replay evaluation
\citep{li2011unbiased} and is also used to compare halting rules for agent
loops \citep{shrivastava2026semantic}.

\section{Conclusion}
In this paper, we asked what a false accept costs a team of agents that ships
at the first accept and shares one budget. It is not only a quality error:
under stop-and-ship it also moves effort away from the tasks the team
understands worst, in a closed form in the verifier's two error rates and the agent's solve
rate. On 4,080 logged attempts, our agents' verifiers accepted 43--72\% of
benchmark-wrong attempts, at rates that depended on the agent's scaffold, and
measured forfeiture followed the accounting at each cap and difficulty
stratum we tested. With
one model per side, own-family judges were not detectably more lenient.

Three practices follow. First, a verifier's two error rates must be measured
for each agent it serves, because an agent's scaffold changes how often the
verifier accepts wrong work (Section~\ref{sec:e2}). Second, a team's result
should be reported against its budget and attempt cap as three numbers:
correct shipments, the share of shipments that are correct, and the share of
tasks that ship. A success rate at a fixed number of attempts per task hides
all three (Section~\ref{sec:stopsel}). Third, a team's output on a hard task
deserves the least trust, because shipment precision falls with difficulty \eqref{eq:winf}.

Our results have three limits, each an open question: whether the accounting
holds when an agent sees its earlier failures, so that attempts are no longer
exchangeable; whether the verifiers' rates and their scaffold dependence
transfer beyond one benchmark; and whether the family result survives more than
one model on each side. Each needs new logs, which \textsc{Assay} replays
unchanged.

These questions also mark where the work can go. For any system that stops at
the first accept, such as a self-debugging agent or a test-driven repair loop,
the \textsc{Assay} protocol can measure how much effort its false accepts
forfeit and on which tasks. These measurements can then guide a forfeiture
formula for that system, as Section~\ref{sec:theory} derives one for
independent attempts, and a verifier, cap or policy that reduces the loss.

\begin{availability}
The production code behind every reported number with its planted-log checks,
the configurations, the judge prompt and the task-to-repository map are available at
\url{https://github.com/KurbanIntelligenceLab/assay}.
\end{availability}

\bibliography{references}

@inproceedings{chen2025scienceagentbench,
  title     = {{ScienceAgentBench}: Toward Rigorous Assessment of Language
               Agents for Data-Driven Scientific Discovery},
  author    = {Chen, Ziru and Chen, Shijie and Ning, Yuting and Zhang, Qianheng
               and Wang, Boshi and Yu, Botao and Li, Yifei and Liao, Zeyi and
               Wei, Chen and Lu, Zitong and Dey, Vishal and Xue, Mingyi and
               Baker, Frazier N. and Burns, Benjamin and Adu-Ampratwum, Daniel
               and Huang, Xuhui and Ning, Xia and Gao, Song and Su, Yu and
               Sun, Huan},
  booktitle = {International Conference on Learning Representations (ICLR)},
  year      = {2025},
  note      = {arXiv:2410.05080}
}

@misc{chen2021codex,
  title     = {Evaluating Large Language Models Trained on Code},
  author    = {Chen, Mark and Tworek, Jerry and Jun, Heewoo and Yuan, Qiming and others},
  year      = {2021},
  note      = {arXiv:2107.03374}
}

@inproceedings{stroebl2024limits,
  title     = {The Limits of Inference Scaling Through Resampling},
  author    = {Stroebl, Benedikt and Kapoor, Sayash and Narayanan, Arvind},
  booktitle = {International Conference on Learning Representations (ICLR)},
  year      = {2026},
  note      = {arXiv:2411.17501}
}

@inproceedings{elephant2026,
  title     = {Seeing the Whole Elephant: A Benchmark for Failure Attribution in
               {LLM}-based Multi-Agent Systems},
  author    = {Chen, Mengzhuo and Wang, Junjie and Mu, Fangwen and Wang, Yawen
               and Liu, Zhe and Feng, Huanxiang and Wang, Qing},
  booktitle = {Proceedings of the 64th Annual Meeting of the Association for
               Computational Linguistics (Volume 1: Long Papers)},
  pages     = {19888--19905},
  year      = {2026},
  doi       = {10.18653/v1/2026.acl-long.912}
}

@article{gerkey2004taxonomy,
  title   = {A Formal Analysis and Taxonomy of Task Allocation in Multi-Robot
             Systems},
  author  = {Gerkey, Brian P. and Matari{\'c}, Maja J.},
  journal = {The International Journal of Robotics Research},
  volume  = {23},
  number  = {9},
  pages   = {939--954},
  year    = {2004},
  doi     = {10.1177/0278364904045564}
}

@article{korsah2013taxonomy,
  title   = {A Comprehensive Taxonomy for Multi-Robot Task Allocation},
  author  = {Korsah, G. Ayorkor and Stentz, Anthony and Dias, M. Bernardine},
  journal = {The International Journal of Robotics Research},
  volume  = {32},
  number  = {12},
  pages   = {1495--1512},
  year    = {2013},
  doi     = {10.1177/0278364913496484}
}

@article{russell1991metareasoning,
  title   = {Principles of Metareasoning},
  author  = {Russell, Stuart and Wefald, Eric},
  journal = {Artificial Intelligence},
  volume  = {49},
  number  = {1--3},
  pages   = {361--395},
  year    = {1991}
}

@article{hansen2001monitoring,
  title   = {Monitoring and Control of Anytime Algorithms: A Dynamic Programming
             Approach},
  author  = {Hansen, Eric A. and Zilberstein, Shlomo},
  journal = {Artificial Intelligence},
  volume  = {126},
  number  = {1--2},
  pages   = {139--157},
  year    = {2001},
  doi     = {10.1016/S0004-3702(00)00068-0}
}

@misc{avestimehr2026nova,
  title  = {{NOVA}: Fundamental Limits of Knowledge Discovery Through {AI}},
  author = {Avestimehr, Salman and Duffy, Ken and M{\'e}dard, Muriel},
  year   = {2026},
  note   = {arXiv:2605.15219}
}

@article{rogan1978prevalence,
  title   = {Estimating Prevalence from the Results of a Screening Test},
  author  = {Rogan, Walter J. and Gladen, Beth},
  journal = {American Journal of Epidemiology},
  volume  = {107},
  number  = {1},
  pages   = {71--76},
  year    = {1978},
  doi     = {10.1093/oxfordjournals.aje.a112510}
}

@misc{vrrstop2026,
  title  = {Verify, Repair, Repeat, or Stop? Robust Stopping for Noisy
            Verify-Repair Loops in {LLM} Agents},
  author = {Wu, Yitao and Shen, Si and Yang, Rui and Peng, Hong and Hu, Bin},
  year   = {2026},
  note   = {arXiv:2607.17641}
}

@inproceedings{rocnreroll2025,
  title     = {{ROC-n-reroll}: How Verifier Imperfection Affects Test-Time Scaling},
  author    = {Dorner, Florian E. and Chen, Yatong and Cruz, Andr{\'e} F. and Yang, Fanny},
  booktitle = {International Conference on Learning Representations (ICLR)},
  year      = {2026},
  note      = {arXiv:2507.12399}
}

@inproceedings{snell2024scaling,
  title     = {Scaling {LLM} Test-Time Compute Optimally Can be More Effective
               than Scaling Parameters for Reasoning},
  author    = {Snell, Charlie and Lee, Jaehoon and Xu, Kelvin and Kumar, Aviral},
  booktitle = {International Conference on Learning Representations (ICLR)},
  year      = {2025},
  note      = {arXiv:2408.03314}
}

@misc{auditfleet2026,
  title  = {One Human, {$N$} Agents: Audit-Budget Allocation for {LLM} Agent Fleets
            under Miscalibrated, Correlated Confidence},
  author = {Zavattari, Cesare and Tommasi, Alessandro and Prencipe, Giuseppe},
  year   = {2026},
  note   = {arXiv:2607.28317}
}

@misc{adap2026,
  title  = {Adaptive Generate-Rank-Verify: Inference-Time Search with Costly
            Verification},
  author = {Dughmi, Shaddin and Haghifam, Mahdi and Kalayci, Yusuf Hakan},
  year   = {2026},
  note   = {arXiv:2605.17609}
}

@inproceedings{judgereport2025,
  title     = {How to Correctly Report {LLM}-as-a-Judge Evaluations},
  author    = {Lee, Chungpa and Zeng, Thomas and Jeong, Jongwon and Sohn, Jy-yong
               and Lee, Kangwook},
  booktitle = {Proceedings of the 43rd International Conference on Machine Learning
               (ICML)},
  series    = {PMLR},
  volume    = {306},
  pages     = {65231--65252},
  year      = {2026},
  note      = {arXiv:2511.21140}
}

@misc{dynscaling2025,
  title  = {{DynScaling}: Efficient Verifier-free Inference Scaling via Dynamic and
            Integrated Sampling},
  author = {Wang, Fei and Wan, Xingchen and Sun, Ruoxi and Chen, Jiefeng and
            Ar{\i}k, Sercan {\"O}.},
  year   = {2025},
  note   = {arXiv:2506.16043}
}

@inproceedings{whoandwhen2025,
  title     = {Which Agent Causes Task Failures and When? On Automated Failure
               Attribution of {LLM} Multi-Agent Systems},
  author    = {Zhang, Shaokun and Yin, Ming and Zhang, Jieyu and Liu, Jiale and Han,
               Zhiguang and Zhang, Jingyang and Li, Beibin and Wang, Chi and Wang,
               Huazheng and Chen, Yiran and Wu, Qingyun},
  booktitle = {Proceedings of the 42nd International Conference on Machine Learning
               (ICML)},
  series    = {PMLR},
  volume    = {267},
  pages     = {76583--76599},
  year      = {2025}
}

@inproceedings{cemri2025why,
  title     = {Why Do Multi-Agent {LLM} Systems Fail?},
  author    = {Cemri, Mert and Pan, Melissa Z. and Yang, Shuyi and Agrawal, Lakshya A.
               and Chopra, Bhavya and Tiwari, Rishabh and Keutzer, Kurt and
               Parameswaran, Aditya and Klein, Dan and Ramchandran, Kannan and
               Zaharia, Matei and Gonzalez, Joseph E. and Stoica, Ion},
  booktitle = {Advances in Neural Information Processing Systems (NeurIPS),
               Datasets and Benchmarks Track},
  year      = {2025},
  note      = {arXiv:2503.13657}
}

@misc{beacon2025,
  title  = {{BEACON}: Bayesian Optimal Stopping for Efficient {LLM} Sampling},
  author = {Wan, Guangya and Xu, Zixin Stephen and Zorc, Sasa and Baucells, Manel and
            Hu, Mengxuan and Wang, Hao and Li, Sheng},
  year   = {2025},
  note   = {arXiv:2510.15945}
}

@misc{falsesuccess2026,
  title  = {From Confident Closing to Silent Failure: Characterizing False Success
            in {LLM} Agents},
  author = {Advani, Laksh},
  year   = {2026},
  note   = {arXiv:2606.09863; ICML 2026 Workshop on Failure Modes of Agentic AI}
}

@misc{harness2026,
  title  = {Stop Comparing {LLM} Agents Without Disclosing the Harness},
  author = {Zhang, Yunbei and Wang, Janet and Ge, Yingqiang and Xu, Weijie and Hamm,
            Jihun and Reddy, Chandan K.},
  year   = {2026},
  note   = {arXiv:2605.23950}
}

@misc{lu2025verification,
  title  = {When Does Verification Pay Off? {A} Closer Look at {LLMs} as Solution
            Verifiers},
  author = {Lu, Jack and Teehan, Ryan and Jin, Jinran and Ren, Mengye},
  year   = {2025},
  note   = {arXiv:2512.02304}
}

@misc{zhao2025onetoken,
  title  = {One Token to Fool {LLM}-as-a-Judge},
  author = {Zhao, Yulai and Liu, Haolin and Yu, Dian and Kung, Sunyuan and
            Chen, Meijia and Mi, Haitao and Yu, Dong},
  year   = {2025},
  note   = {arXiv:2507.08794}
}

@inproceedings{goel2025great,
  title     = {Great Models Think Alike and This Undermines {AI} Oversight},
  author    = {Goel, Shashwat and Str{\"u}ber, Joschka and Auzina, Ilze Amanda and
               Chandra, Karuna K. and Kumaraguru, Ponnurangam and Kiela, Douwe and
               Prabhu, Ameya and Bethge, Matthias and Geiping, Jonas},
  booktitle = {Proceedings of the 42nd International Conference on Machine Learning
               (ICML)},
  series    = {PMLR},
  volume    = {267},
  pages     = {19621--19678},
  year      = {2025}
}

@article{kapoor2025agents,
  title   = {{AI} Agents That Matter},
  author  = {Kapoor, Sayash and Stroebl, Benedikt and Siegel, Zachary S. and Nadgir,
             Nitya and Narayanan, Arvind},
  journal = {Transactions on Machine Learning Research},
  year    = {2025}
}

@misc{actordefer2026,
  title  = {Budgeted Act-or-Defer Multi-Agent {LLM} Deliberation with Local
            Reliability Bounds},
  author = {Wang, Mengdie Flora and Xie, Haochen and Wang, Guanghui and Zhang, Devin
            and Woo, Jae Oh},
  year   = {2026},
  note   = {arXiv:2606.29654}
}

@misc{shrivastava2026semantic,
  title  = {Semantic Early-Stopping for Iterative {LLM} Agent Loops: A
            Judge-Efficient Study of When to Halt},
  author = {Shrivastava, Sahil},
  year   = {2026},
  note   = {arXiv:2606.27009}
}

@inproceedings{chen2025selfdebug,
  author    = {Chen, Xiancai and Tao, Zhengwei and Zhang, Kechi and Zhou, Changzhi and Zhang, Xinyu and Gu, Wanli and He, Yuanpeng and Zhang, Mengdi and Cai, Xunliang and Zhao, Haiyan and Jin, Zhi},
  title     = {Revisit Self-Debugging with Self-Generated Tests for Code Generation},
  booktitle = {Proceedings of the 63rd Annual Meeting of the Association for Computational Linguistics (Volume 1: Long Papers)},
  year      = {2025},
  pages     = {18003--18023},
  doi       = {10.18653/v1/2025.acl-long.881}
}

@inproceedings{qi2015plausibility,
  author    = {Qi, Zichao and Long, Fan and Achour, Sara and Rinard, Martin},
  title     = {An Analysis of Patch Plausibility and Correctness for Generate-and-Validate Patch Generation Systems},
  booktitle = {Proceedings of the 2015 International Symposium on Software Testing and Analysis (ISSTA)},
  year      = {2015},
  doi       = {10.1145/2771783.2771791}
}

@inproceedings{smith2015cure,
  author    = {Smith, Edward K. and Barr, Earl T. and Le Goues, Claire and Brun, Yuriy},
  title     = {Is the Cure Worse Than the Disease? {Overfitting} in Automated Program Repair},
  booktitle = {Proceedings of the 10th Joint Meeting on Foundations of Software Engineering (ESEC/FSE)},
  year      = {2015},
  doi       = {10.1145/2786805.2786825}
}

@misc{aleithan2024swebenchplus,
  author       = {Aleithan, Reem and Xue, Haoran and Mohajer, Mohammad Mahdi and Nnorom, Elijah and Uddin, Gias and Wang, Song},
  title        = {{SWE-Bench+}: Enhanced Coding Benchmark for {LLMs}},
  year         = {2024},
  note         = {arXiv:2410.06992}
}

@inproceedings{huang2024selfcorrect,
  title     = {Large Language Models Cannot Self-Correct Reasoning Yet},
  author    = {Huang, Jie and Chen, Xinyun and Mishra, Swaroop and Zheng, Huaixiu Steven
               and Yu, Adams Wei and Song, Xinying and Zhou, Denny},
  booktitle = {International Conference on Learning Representations (ICLR)},
  year      = {2024},
  note      = {arXiv:2310.01798}
}

@inproceedings{panickssery2024llm,
  title     = {{LLM} Evaluators Recognize and Favor Their Own Generations},
  author    = {Panickssery, Arjun and Bowman, Samuel R. and Feng, Shi},
  booktitle = {Advances in Neural Information Processing Systems (NeurIPS)},
  volume    = {37},
  pages     = {68772--68802},
  year      = {2024},
  note      = {arXiv:2404.13076}
}

@inproceedings{zheng2023judging,
  title     = {Judging {LLM}-as-a-Judge with {MT-Bench} and {Chatbot Arena}},
  author    = {Zheng, Lianmin and Chiang, Wei-Lin and Sheng, Ying and Zhuang, Siyuan and
               Wu, Zhanghao and Zhuang, Yonghao and Lin, Zi and Li, Zhuohan and Li, Dacheng
               and Xing, Eric P. and Zhang, Hao and Gonzalez, Joseph E. and Stoica, Ion},
  booktitle = {Advances in Neural Information Processing Systems (NeurIPS),
               Datasets and Benchmarks Track},
  volume    = {36},
  pages     = {46595--46623},
  year      = {2023},
  note      = {arXiv:2306.05685}
}

@article{simon1975optimal,
  title   = {Optimal Problem-Solving Search: All-or-None Solutions},
  author  = {Simon, Herbert A. and Kadane, Joseph B.},
  journal = {Artificial Intelligence},
  volume  = {6},
  number  = {3},
  pages   = {235--247},
  year    = {1975},
  doi     = {10.1016/0004-3702(75)90002-8}
}

@article{wald1945sequential,
  title   = {Sequential Tests of Statistical Hypotheses},
  author  = {Wald, Abraham},
  journal = {The Annals of Mathematical Statistics},
  volume  = {16},
  number  = {2},
  pages   = {117--186},
  year    = {1945},
  doi     = {10.1214/aoms/1177731118}
}

@inproceedings{li2011unbiased,
  title     = {Unbiased Offline Evaluation of Contextual-Bandit-Based News Article
               Recommendation Algorithms},
  author    = {Li, Lihong and Chu, Wei and Langford, John and Wang, Xuanhui},
  booktitle = {Proceedings of the Fourth ACM International Conference on Web Search and
               Data Mining (WSDM)},
  pages     = {297--306},
  year      = {2011},
  doi       = {10.1145/1935826.1935878}
}

\appendix
\section{Proofs, method notes, and result details}
\label{app:details}
\noindent Notation follows the main text. $p_t$ is the chance an attempt on task
$t$ is correct, $\eta_t$ and $\alpha_t$ are the verifier's sensitivity and
false-accept rate, $r_t=p_t\eta_t$, $q_t=r_t+(1-p_t)\alpha_t$, $N_t$ counts
attempts spent on task $t$, $B$ is the total budget over $T$ tasks, $K$ is the
persistence limit, $\yield$ counts correct shipments, $\Prec_t=r_t/q_t$, and
$\Ecap(x,K)=\sum_{i=0}^{K-1}(1-x)^i=\bigl(1-(1-x)^K\bigr)/x$ for $x>0$ with
$\Ecap(0,K)=K$ and $\Ecap(x,\infty)=1/x$. Nothing in A.1 or A.2 is claimed as
novel.

\subsection{The allocation program}

Each agent--task pair is a separate unit with its own rates, as in the
replays of Section~\ref{sec:exp}. Write $L_t$ for the index of the first accept on unit
$t$, capped at $K$ if a persistence limit applies; a unit absorbs at most $L_t$
attempts, $\mathbb{E}[L_t]\le1/q_t$, and $L_t$ does not depend on the policy.

\begin{proposition}[Allocation bound]\label{prop:lp}
Every non-anticipating policy with budget $B$ satisfies
$\mathbb{E}[\yield]\le V^\star(B)$, where
\begin{equation}\label{eq:lp}
V^\star(B)=\max\Bigl\{\textstyle\sum_t r_t n_t \;:\;
\sum_t n_t\le B,\; 0\le n_t\le 1/q_t \Bigr\}.
\end{equation}
$V^\star$ is concave and piecewise linear in $B$, and filling units in
descending $r_t$ attains it.
\end{proposition}

\begin{proof}
$N_t\le L_t$ on every path, so $\mathbb{E}[N_t]\le1/q_t$, and $\sum_tN_t\le B$
gives $\sum_t\mathbb{E}[N_t]\le B$. By Lemma~\ref{lem:wald},
$\mathbb{E}[\yield]=\sum_tr_t\,\mathbb{E}[N_t]$ is the objective of
\eqref{eq:lp} at a feasible point. The program is a fractional knapsack with
unit weights, solved exactly by descending value density, and its value is a
concave piecewise-linear function of $B$.
\end{proof}

\begin{proposition}[The greedy order is optimal]\label{prop:greedy}
With the rates known, the policy that always serves the open unit with the
largest $r_t$ maximizes $\mathbb{E}[\yield]$ among all non-anticipating
policies. If nonnegative estimates satisfy $\max_t|\hat r_t-r_t|\le\varepsilon$,
the greedy policy by $\hat r$ loses at most $2\varepsilon B$ in expected yield.
\end{proposition}

\begin{proof}
Fix every unit's attempt sequence, and with it the $L_t$. Any policy's counts
satisfy $0\le N_t\le L_t$ and $\sum_tN_t\le B$. For nonnegative weights $w$,
$\sum_tw_tn_t$ is maximized over these constraints by filling units in
descending $w_t$, each up to $L_t$, and the greedy policy by $w$ produces
exactly this allocation on every path, because it learns $L_t$ when unit $t$
closes. With $w=r$, greedy maximizes $\sum_tr_tN_t$ on every path, and
Lemma~\ref{lem:wald} turns this into the claim for $\mathbb{E}[\yield]$. For
the estimates, with $N^{\hat r}$ and $N^{r}$ the two greedy allocations, on
every path
$\sum_tr_tN^{\hat r}_t\ge\sum_t\hat r_tN^{\hat r}_t-\varepsilon B
\ge\sum_t\hat r_tN^{r}_t-\varepsilon B\ge\sum_tr_tN^{r}_t-2\varepsilon B$;
taking expectations gives the bound.
\end{proof}

\paragraph{Why the bound is not attained} The pathwise optimum is a concave
function of the capacities $L_t$, so by Jensen's inequality its expectation,
which the greedy policy attains, is at most its value at $\mathbb{E}[L_t]\le
1/q_t$, which is at most $V^\star(B)$. The gap comes from random closing times,
not from a lack of adaptivity.

\begin{proposition}[When the uniform budget is optimal]\label{prop:uniform}
The uniform allocation $n^{u}_t=\min\{1/q_t,B/T\}$ attains $V^\star(B)$ if and
only if every unit it leaves below capacity ($1/q_t>B/T$) has the smallest
$r_t$ in the backlog and, when some unit needs less than its share
($1/q_t<B/T$, so part of the budget goes unspent), those units below capacity
have $r_t=0$.
\end{proposition}

\begin{proof}
A feasible allocation of the fractional knapsack \eqref{eq:lp} is optimal if
and only if no attempt can move from a unit $s$ with $n_s>0$ to a unit $t$
with $n_t<1/q_t$ and $r_t>r_s$, and no unspent budget can go to a unit with
$n_t<1/q_t$ and $r_t>0$. The uniform allocation gives every unit a positive
share, so the first condition says each unit below capacity has the smallest
$r_t$, and the second that such units have $r_t=0$ whenever budget is left
unspent.
\end{proof}

\noindent The condition is weaker than equal rates: with $r=(0.5,0.1)$,
capacities $(1,10)$ and $B=2$ the uniform allocation is optimal although the
rates differ and $B<\sum_t1/q_t$. Conversely, a budget that covers the total
capacity does not suffice when capacities are unequal, since the uniform share
then leaves large units unfilled.

\paragraph{Units that share a task} If several agents' units on one task
close together, because a task ships once, the program needs
$\sum_ar_{a,t}n_{a,t}\le1$ for every task, and greedy fill is no longer
guaranteed optimal. We do not derive the optimal policy for that case; Section~\ref{sec:stopsel} of the
paper compares four task-level policies on the logs (Section~A.8).

\paragraph{Numerical checks} \emph{assay\_verify\_math.py} confirms the
greedy order against all 120 static orders on 150 random five-unit instances
by exact dynamic programming (check M7c), the estimation bound (M7d), and the
uniform condition on 20{,}000 random and constructed instances (M7b).

\subsection{Recovering difficulty behind the verifier}

\begin{proposition}[Rogan--Gladen]\label{prop:ident}
With $(\eta_t,\alpha_t)$ known, $p_t$ is identified from accept indicators if
and only if $\eta_t\neq\alpha_t$, in which case
$\hat p_t=(\hat q_t-\alpha_t)/(\eta_t-\alpha_t)$ is unbiased with
$\operatorname{Var}(\hat p_t)=q_t(1-q_t)/\bigl(n(\eta_t-\alpha_t)^2\bigr)$ over
$n$ attempts.
\end{proposition}

\begin{proof}
$q_t=\alpha_t+p_t(\eta_t-\alpha_t)$ is affine in $p_t$ with slope
$\eta_t-\alpha_t$, hence invertible exactly when the slope is nonzero; with a
zero slope $q_t=\alpha_t$ for every $p_t$ and no function of the accept
distribution separates two values of $p_t$. Inverting gives the estimator,
and the variance is that of an affine transform of a binomial mean.
\end{proof}

The paper does not use this estimator. The proposition supports one
statement in Section~\ref{sec:alloc}: the margin $\eta-\alpha$, not accuracy, limits how
well a team can recover difficulty from its own accept signals.

\subsection{Correlated verification}

Section~\ref{sec:corr} states this result in words.

\begin{proposition}[Correlated verification]\label{prop:corrA}
Compare a verifier with rates $\{(\eta_t,\alpha_t)\}$ against one with the same
$\{\eta_t\}$ and the constant false-accept rate
$\bar\alpha=\frac1T\sum_t\alpha_t$, at any cap $K$. If $\alpha_t$ is
non-increasing in $p_t$ across the backlog, then (i) the attempt-pooled
precision $\sum_tr_t/\sum_tq_t$ is no larger under the first verifier, and
(ii) $W_t^{(K)}$ is no smaller for each task with $\alpha_t\ge\bar\alpha$ and no
larger for each other task, so the two forfeiture profiles cross at most once,
from above, and forfeiture on the hardest task minus forfeiture on the easiest
does not shrink. If $\alpha_t$ is non-decreasing in $p_t$, every inequality
reverses.
\end{proposition}

\begin{proof}
Let $\bar\alpha=\frac1T\sum_t\alpha_t$ and let the comparison verifier use
$\alpha'_t=\bar\alpha$ with the same $\eta_t$.

(i) $\sum_tq_t=\sum_tr_t+\sum_t(1-p_t)\alpha_t$, and $r_t$ is common to both
verifiers. If $\alpha_t$ is non-increasing in $p_t$, then for all $s,t$,
$\bigl((1-p_s)-(1-p_t)\bigr)(\alpha_s-\alpha_t)\ge0$ (when $p_s=p_t$ the first
factor vanishes). Summing over $s,t$ gives Chebyshev's sum inequality
$T\sum_t(1-p_t)\alpha_t\ge\sum_t(1-p_t)\sum_t\alpha_t$, that is
$\sum_t(1-p_t)\alpha_t\ge\bar\alpha\sum_t(1-p_t)$. The pooled denominator is
therefore no smaller, and pooled precision no larger. If $\alpha_t$ is
non-decreasing in $p_t$, every product above is $\le0$ and the inequality
reverses.

(ii) At fixed $(p_t,\eta_t)$ and any $K\ge1$, $q_t$ increases in $\alpha_t$
and $\Ecap(\cdot,K)$ is non-increasing, so $W_t^{(K)}=1-\Ecap(q_t,K)/
\Ecap(r_t,K)$ is non-decreasing in $\alpha_t$. Hence $W_t^{(K)}\ge W_t'^{(K)}$
wherever $\alpha_t\ge\bar\alpha$ and $W_t^{(K)}\le W_t'^{(K)}$ elsewhere. If
$\alpha_t$ is non-increasing in $p_t$, the tasks with $\alpha_t\ge\bar\alpha$
are the harder ones, so the difference of the two profiles changes sign at most once along $p_t$,
from $\ge0$ to $\le0$, when tasks with equal $p_t$ are ordered by decreasing
$\alpha_t$. The hardest task has the
largest $\alpha_t$, which is at least $\bar\alpha$, and the easiest the
smallest, which is at most $\bar\alpha$, so hardest-minus-easiest forfeiture
is no smaller than under $\alpha'$. Reversing the order of $\alpha_t$
reverses each statement.
\end{proof}

\paragraph{Numerical check} Over 3,000 random backlogs with 3 to 29 tasks,
$p_t$ uniform on $[0.02,0.98]$, $\eta_t$ uniform on $[0.3,1]$ and sorted
$\alpha_t$ uniform on $[0.01,0.95]$, none violated (i), the single crossing,
the hardest-minus-easiest statement, or the reversal
(\emph{assay\_verify\_theory.py}, check group T5).

\paragraph{Which precision} The proposition covers attempt-pooled precision,
which an equal-$M$ log measures. It does not extend to shipment-weighted
precision $\frac1T\sum_t\Prec_t$, a nonlinear average. Over random backlogs
matched on $\bar\alpha$ the shipment-weighted inequality reversed in 28\% of
backlogs under one backlog generator and in 66\% under the generator
above, so its failure rate depends on how backlogs are drawn;
only the pooled statement is claimed.

\subsection{Proofs and numerical checks for Section~\ref{sec:theory}}

\begin{proof}[Proof of Lemma~\ref{lem:wald}]
Fix $t$ and let $C_j$ and $A_j$ indicate that the $j$-th attempt on $t$ is
correct and accepted. The task ships a correct artifact iff its first accept
is correct, so $\yield_t=\sum_{j\ge1}\ind{N_t\ge j}\,C_jA_j$. The event
$\{N_t\ge j\}$ is determined by the history strictly before attempt $j$ and by
the policy's own randomization, both independent of $(C_j,A_j)$ under
Assumption~\ref{a:iid}. Hence $\mathbb{E}[\yield_t]=\sum_j\Pr(N_t\ge
j)\,\mathbb{E}[C_jA_j]=p_t\eta_t\,\mathbb{E}[N_t]$; summing over $t$ gives the
first claim, and dividing by $\mathbb{E}[N_t]>0$ the second.
\end{proof}

\begin{proof}[Proof of Proposition~\ref{cor:withdraw}]
Under the verifier $\mathbb{E}[N_t]=\Ecap(q_t,K)$. The reference accepts exactly
the correct-and-accepted attempts, whose rate is $r_t$, so under it
$\mathbb{E}[N_t]=\Ecap(r_t,K)$. Eq.~\eqref{eq:wk} is one minus their
ratio, and $\Ecap(x,\infty)=1/x$ gives Eq.~(2).
\end{proof}

\begin{proof}[Proof of Proposition~\ref{prop:regress}]
Fix $\eta,\alpha$ and drop the index $t$. For $K=\infty$,
$W^{(\infty)}=(1-p)\alpha/q$ with $q=\alpha+p(\eta-\alpha)>0$, and
$\mathrm{d}W^{(\infty)}/\mathrm{d}p=-\alpha\eta/q^2<0$. For finite $K\ge2$ let
$G(y)=\sum_{i<K}y^i$ and $h=G'/G$, which is positive on $(0,\infty)$. Since
$\Ecap(x,K)=G(1-x)$, $R:=1-W^{(K)}=G(w)/G(u)$ with $u=1-p\eta$ and
$w=1-q=1-p\eta-(1-p)\alpha$. Substituting $p=(1-u)/\eta$ gives $w=\gamma u+\delta$ with
$\gamma=1-\alpha/\eta$ and $\delta=\alpha(1-\eta)/\eta\ge0$; for $p\in(0,1)$,
$u\in(0,1)$ and $w-u=-(1-p)\alpha<0$.

\emph{Claim:} $y\,h(y)$ is strictly increasing on $(0,\infty)$. With $y=e^s$,
$g(s)=\log G(e^s)=\log\sum_{i<K}e^{is}$ is a log-sum-exp of affine functions
with at least two distinct slopes, hence strictly convex, and
$g'(s)=y\,h(y)$.

Now $\frac{\mathrm{d}}{\mathrm{d}u}\log R=\gamma\,h(w)-h(u)$. If $\gamma\le0$ this is at most $-h(u)<0$.
If $\gamma>0$, then $w\ge \gamma u>0$, and the claim with $w<u$ gives
$\gamma\,h(w)=\frac{\gamma}{w}\,w\,h(w)<\frac{\gamma}{w}\,u\,h(u)=\frac{\gamma u}{w}\,h(u)\le h(u)$,
because $\gamma u\le w$. Either way $\frac{\mathrm{d}}{\mathrm{d}u}\log R<0$, and since
$\mathrm{d}u/\mathrm{d}p=-\eta<0$, $R$ strictly increases in $p$, so $W^{(K)}=1-R$ strictly
decreases.
\end{proof}

\paragraph{Scope of Proposition~\ref{prop:regress}} The hypotheses are needed: with $\alpha=0$, $W^{(K)}\equiv0$;
with $K=1$, $W^{(1)}\equiv0$. The case $\eta<\alpha$ (a verifier worse than
chance) is covered by $\gamma<0$.

\paragraph{Numerical checks} Two independent scripts check Proposition~\ref{prop:regress}.
\emph{assay\_verify\_theory.py} (group T3) finds no violation of strict
decrease on 40{,}000 curves with $K$ from 2 to 1{,}000.
\emph{assay\_verify\_math.py} confirms $v=cu+d$ and the $K=2$ derivative
$dR/dp=\alpha(2-\eta)/(2-r)^2$ symbolically (checks M4a, M4b), the lemma for
$K=2$ to 400 on a 4{,}000-point grid (M4c), and strict decrease on 22{,}000
random curves with $K$ from 2 to 1{,}000 and $K=\infty$ (M4d). Each
monotonicity test was first shown to catch a planted bump.
\subsection{Calibration of the forfeiture test}

\paragraph{The test} The forfeiture test measures and predicts on the same
pairs. A pair's predicted consumption, under the verifier
and under the reference, is the expected capped first-accept time over random
orders of its own $M$ logged outcomes: with $m$ accepting attempts it is
$\sum_{i=0}^{K-1}\binom{M-m}{i}\big/\binom{M}{i}$ for $K\le M$. Whenever attempt order is exchangeable it equals the replay's expected
consumption given the pair's outcomes, and under Assumption~\ref{a:iid} it is exactly
unbiased for $\Ecap(q,K)$; it tends to $\Ecap(m/M,K)$ as $M$ grows. The null permutes attempt order within
pairs, leaving every pair's attempts unchanged. Plugging the frequency $m/M$
into Eq.~\eqref{eq:wk} instead is biased at small $M$ because $\Ecap(\cdot,K)$ is convex:
on 1{,}200 planted logs it shifts the paired difference by $-0.022$ on
average, against $-0.001$ for the exact form (\emph{assay\_e4\_audit.py
--extras}).

\paragraph{Why a pooled test fails} A simpler test splits each stratum's
pairs into two halves by task, measures forfeiture by replay on one half, and
predicts it by plugging the other half's pooled $(\hat p,\hat\eta,\hat\alpha)$
into Eq.~\eqref{eq:wk}; its null is parametric, regenerating logs with
each verifier's rates held equal on every pair. Eq.~\eqref{eq:wk} is nonlinear in the
rates, so pooling rates across pairs whose $(p,\eta,\alpha)$ differ and then
applying the formula does not give the mean of the pairs' forfeitures. A null
that holds the rates equal across pairs cannot reproduce that bias, so the
test rejects when the identity holds.

\paragraph{A second implementation (synthetic)} A second implementation of both
tests, written from the description above (\emph{assay\_e4\_audit.py}), was
applied to planted logs in which attempts are independent and identically
distributed by construction: 4 agents $\times$ 102 tasks $\times$ 10 attempts,
$K=10$, five strata from other agents' attempts, task difficulty with a
logit standard deviation of 1.6, and pair-level heterogeneity of $\eta$ and
$\alpha$ scaled by a factor $\kappa$. Each row uses 60 datasets and 150 null
draws per dataset.

\begin{center}\small
\begin{tabular}{@{}ccc@{}}
\toprule
heterogeneity & \multicolumn{2}{c}{rejection rate [95\% Wilson interval]}\\
\cmidrule(l){2-3}
$\kappa$ & pooled test & within-pair test \\
\midrule
0.0 & 0.48 [0.36, 0.61] & 0.02 [0.00, 0.09] \\
0.5 & 0.47 [0.35, 0.59] & 0.05 [0.02, 0.14] \\
1.0 & 0.70 [0.57, 0.80] & 0.07 [0.03, 0.16] \\
1.5 & 0.95 [0.86, 0.98] & 0.07 [0.03, 0.16] \\
\bottomrule
\end{tabular}
\end{center}

\noindent The pooled test is miscalibrated even without rate heterogeneity,
because its null treats noisy per-pair $\hat p$ as truth, and it gets worse
as heterogeneity grows. The within-pair test's rates (2--7\%, from 1, 3, 4 and 4 rejections in 60) are
consistent with its nominal 5\% level; with 60 datasets per row the Wilson
intervals reach 16\%, so the calibration rules out gross size distortion but
not a size of, say, 10\%. The pooled test's counts are 29, 28, 42 and 57. Against
a planted order violation, a false-accept rate that drifts linearly across the
ten attempts, the within-pair test rejects in 98\% of datasets when the drift is
half the rate and in 100\% when it equals the rate. It is blind to
violations that leave the attempt order exchangeable. These are properties of the tests on synthetic logs, not measurements of
agents; the script runs either test on any attempt log in the released
format.

\paragraph{Validation in the released pipeline} Our released pipeline's own
planted-log check agrees: the pooled estimator rejected 99 of 100
heterogeneous datasets although the identity held by construction, and the
within-pair test rejected 6 of 100 homogeneous and 10 of 100 heterogeneous
ones.

\paragraph{The yield-per-attempt criterion} A flat pooled ratio of correct
shipments per attempt to $\hat p\hat\eta$ across strata of $\hat\alpha$ is not a
valid criterion for Lemma~\ref{lem:wald}. Pooling weights each pair by the attempts it consumes, and pairs
that close quickly consume few, so the ratio climbs even when the model holds.
On planted logs (600 datasets at heterogeneity 1.0, same-family-judge rates) it
climbs from 0.74 to 0.99 across five strata of $\hat\alpha$, and order-free
replays of the same pairs climb alike (the ratio of the two stays between
0.995 and 1.004). The
comparison with order-free replays is therefore the valid test of Lemma~\ref{lem:wald}
(synthetic; \emph{assay\_e4\_audit.py --extras}). On the
logged attempts the pooled ratio climbs from 0.28 to 0.96 across five strata
of $\hat\alpha$ for the same-family judge, and order-free replays of the same
pairs climb alike (0.28 to 1.01). The slope of the pooled ratio across the
strata, 0.63, lies inside its order-free interval [0.48, 0.91]. Against the
order-free replays the five ratios are 1.00, 1.02, 1.07, 0.94 and 0.95.

\subsection{Method notes}

Choices not covered in Section~\ref{sec:exp}.

\begin{enumerate}[leftmargin=1.2em,itemsep=2pt]
\item \textbf{Verifier labels.} A sixth logged signal, agreement between
attempts, compares an attempt with later attempts and so cannot stop a task;
it is not analyzed. Our code numbers it $v_3$, so their
$v_4$, $v_5$ and $v_6$ are $v_3$, $v_4$ and $v_5$ here.
\item \textbf{Judge input.} The judges in the logging pass saw a lossy text
summary of the outputs, so all attempts were re-judged on the files as
produced (Section~A.8). One judge model is
text-only.
\item \textbf{Clustering unit.} Confidence intervals cluster by source
repository (30), the unit the released annotations identify.
\item \textbf{Multiplicity.} The five secondary tests form one Holm family
(Section~A.8). The cap sweep, trend test and qualitative review are diagnostic.
\end{enumerate}

\subsection{Experiment map}

Every experiment answers one question and tests one claim or prediction of
the main text.

\begin{table}[t]
\centering\scriptsize
\setlength{\tabcolsep}{3pt}
\begin{tabular}{@{}>{\raggedright\arraybackslash}p{0.7in}>{\raggedright\arraybackslash}p{1.1in}>{\raggedright\arraybackslash}p{0.95in}>{\raggedright\arraybackslash}p{1.2in}>{\raggedright\arraybackslash}p{0.75in}>{\raggedright\arraybackslash}p{0.7in}@{}}
\toprule
Experiment (section) & Question & Prediction & Design & Metric & Claim\\
\midrule
Planted logs (5.1) & Do the estimator and the test recover a known truth? & Rejection at the nominal rate when Eq.~\eqref{eq:wk} holds. & Planted logs with known rates; planted order drift. & Rejection rate. & Instrument\\
Logging pass (5.2) & Produce the logs every analysis replays. & None. & 4 agents $\times$ 102 tasks $\times$ 10 unconditional attempts, temperature 0.7. & Attempt counts. & All.\\
Error rates (5.3) & How often do the verifiers accept wrong attempts, and does that depend on the agent? & Every margin above zero. & $\hat\eta,\hat\alpha$ per verifier and agent; held-out discipline transfer. & $\eta$, $\alpha$, margin. & Model inputs\\
Re-judging (5.2, 5.3) & Does what a judge sees change its rates? & Seeing figures lowers $\alpha$. & Re-judge all attempts: logging-pass summary, F, FI. & $\alpha$, margin, decision flips. & Judge validity\\
Forfeiture test (5.4) & Does logged forfeiture follow the accounting? & Measured equals the finite-sample prediction. & Per-pair replay against prediction; within-pair permutation null. & Paired difference, slope. & Assumption~\ref{a:iid} (via Proposition~\ref{cor:withdraw})\\
Regressivity (5.4) & Is forfeiture regressive by the predicted amount? & Forfeiture falls with the solve rate, at the slope of Eq.~\eqref{eq:wk}. & Stratum forfeiture against difficulty. & Slope. & Proposition~\ref{prop:regress}\\
Cap sweep and controls (5.4, A.8) & Is the finite-cap form needed, and do the controls behave? & The limit fails at small $K$; control $W\approx0$; placebo margin 0. & Cap sweep $K=3,5,10$; judge at threshold 90; accepts shuffled within task. & Difference, $W$, margin. & Remark~\ref{rem:cap}\\
Trend test (5.4, A.8) & Is attempt order exchangeable? & No trend. & One-degree-of-freedom trend test on correctness and accept bits. & $p$-value. & Assumption~\ref{a:iid}\\
Yield per attempt (5.5) & Do false accepts leave yield per attempt unchanged? & Rate equals $\hat p\hat\eta$ whatever $\hat\alpha$. & Ratios across $\hat\alpha$ strata against order-free replays. & Ratio, slope, rate. & Lemma~\ref{lem:wald}\\
Family comparison (5.6) & Does a same-family judge share the solver's blind spots? & Its false accepts gather on hard tasks. & Condition F; repeated on the 38 non-figure tasks. & Correlation of $\alpha$ with difficulty, pooled precision, leniency. & Sec.~3.3\\
Selection comparison (5.7) & Do stopping and selecting ship different things? & The regimes differ. & Matched attempts; best-of-$n$ ranked by the judge's score, always-ship and thresholded. & Yield, precision. & Regime\\
Allocation replay (5.7) & Where should a budget go? & \textsc{Index} is at least \textsc{Uniform}; \textsc{Oracle} is optimal (A.1). & Replay at three attempts per pair, at dollar budgets and with agents sharing each task. & Yield, precision, coverage. & Sec.~3.4\\
Qualitative review (5.3) & What do the verifiers miss, and what is abandoned? & None (descriptive). & 20 accepted-but-wrong artifacts and 20 abandoned tasks, hand-coded. & Categories. & Interpretation\\
\bottomrule
\end{tabular}
\end{table}

\subsection{Setup and result details}

This section holds reproducibility details and secondary results moved from
Section~\ref{sec:exp}.

\paragraph{Timing and reproduction} The logging pass ran on 21--22 September
2026 and produced 4,080 attempts. It took
21.6 hours of wall clock for the slowest of eight shards. Provider sampling is
not seed-reproducible, so the logged attempts, not regeneration, are the unit
of reproduction. Because a self-debugging attempt costs more than a direct
one, comparisons across scaffolds count attempts, not tokens, and the
allocation replay repeats under dollar budgets.

\paragraph{Benchmark, models and execution} ScienceAgentBench at repository
commit c26e151 (dataset revision 9c6e96c), all 102 tasks. Solvers and judges
were called through OpenRouter with fallbacks disabled: DeepSeek-V4-Pro served
by Alibaba and Claude-Sonnet-5 by Claude Platform on AWS. The judge prompt is
\texttt{configs/judge\_prompt.txt} in our code release (SHA-256 00d961be\ldots c3ed).
Programs run in a container within the attempt's time cap, 2,400 seconds
including repairs, and the benchmark's evaluator runs in a separate container
invocation (1,800 seconds). The self-debugging scaffold stops when the program
runs and writes its required output, when a repair repeats the previous
program, or at the time cap; the time cap and a limit of ten repair rounds are set in the configuration
and as code defaults (configs/default.yaml, code/assay\_sab\_adapter.py), and
the logs show at most ten rounds. Each judge accepts at a score
of 50 or above, a threshold fixed before data collection.

\paragraph{The logging-pass judge input} In the logging pass the judges saw a text summary in which
figures became $32\times32$ gray block averages, the text columns of CSV tables
were dropped, and text files were replaced by a hash. The re-judging therefore covered every attempt
on the files as produced.

\paragraph{Re-judging calls} The 10,888 calls are both judges on every attempt
under F (8,160), Claude on the 2,128 attempts with images under FI, and a
300-attempt re-test per judge (600). Each judge returns a score from 0 to 100 at
temperature 0; four FI calls and one F call returned no score and stay
undefined.

\paragraph{What a judge sees} DeepSeek-V4-Pro reads only text, so it sees no
figure in either condition, although 64 of the 102 tasks (2,560 attempts)
deliver one. On 2,123 figure attempts, showing Claude the image lowers its
false-accept rate from 0.74 to 0.60 and raises its margin by 0.16 [0.08,
0.25], changing 21\% of its decisions against 6\% for a plain re-test.
DeepSeek, by contrast, accepts 99\% of correct and 70\% of wrong figure
attempts, so there its decisions rest on code and file names. The tests of
Sections~\ref{sec:e4} and~\ref{sec:yieldexp} reach the same verdicts under all three judge inputs.

\paragraph{Intervals of Table~\ref{tab:verifiers}} 95\% CIs of $\hat\alpha$ for $v_1,v_2,v_3,v_4,v_5$: [0.64, 0.80], [0.62, 0.79], [0.38, 0.56], [0.35, 0.52], [0.63, 0.79]; of the judges' $\hat\eta$: [0.70, 0.92]. 95\% CIs of $\Delta\hat\eta$ lie in [$-0.07$, 0.06].

\paragraph{Transfer across disciplines} Estimated on three of the benchmark's
four disciplines, the verifiers' rates fall inside the held-out discipline's
interval in every case for the free verifiers and in 13 of 16 cases for the
judges, missing by at most 0.05.

\paragraph{Why $v_5$ behaves like $v_2$} $v_2$ already accepts every correct
attempt and 71\% of wrong ones, so accepting when either $v_2$ or the
cross-family judge accepts adds few accepts. $v_5$ makes $v_4$'s call; its
token mean (3,217) also covers the three attempts on which $v_4$ returned no
score, which $v_4$'s mean (3,211) excludes.

\paragraph{The family comparison on the 38 non-figure tasks} On the tasks without a figure, where
both judges see the whole deliverable, the family difference is $+0.02$
[$-0.14$, $0.14$] in the correlation of false accepts with difficulty, $+0.003$
[$-0.054$, $0.066$] in attempt-pooled precision, and $-0.045$ [$-0.170$,
$0.068$] in own-family leniency. Matching the two judges' mean false-accept
rates by threshold on all tasks leaves the difference in
correlation null: $-0.05$ [$-0.16$, $0.06$] with the same-family judge's
threshold at 61 (false-accept rates 0.466 and 0.469), and $-0.05$ [$-0.14$,
$0.04$] with the cross-family judge's at 40 (0.485 and 0.482); the difference
in precision is $-0.012$ [$-0.030$, $0.008$] and $-0.009$ [$-0.028$, $0.012$].

\paragraph{Error rates on non-figure and figure tasks} Gold labels on the 38
non-figure tasks are executable checks; on the 64 figure tasks they are
GPT-4o judgments. Judge input FI; intervals resample the 19 and 24
repositories present (Table~\ref{tab:nonfig}).

\begin{table}[t]
\centering\small
\caption{Error rates on non-figure and figure tasks (judge input FI).}
\label{tab:nonfig}
\begin{tabular}{@{}lcccc@{}}
\toprule
& \multicolumn{2}{c}{non-figure (38 tasks)} & \multicolumn{2}{c}{figure (64 tasks)}\\
\cmidrule(lr){2-3}\cmidrule(l){4-5}
& $\hat\alpha$ & margin & $\hat\alpha$ & margin \\
\midrule
$v_1$ & 0.68 [0.58, 0.78] & 0.32 [0.22, 0.42] & 0.76 [0.66, 0.85] & 0.24 [0.15, 0.34] \\
$v_2$ & 0.67 [0.57, 0.78] & 0.33 [0.22, 0.43] & 0.74 [0.62, 0.83] & 0.26 [0.17, 0.38] \\
$v_3$ & 0.26 [0.19, 0.36] & 0.29 [0.06, 0.52] & 0.62 [0.50, 0.73] & 0.32 [0.19, 0.45] \\
$v_4$ & 0.28 [0.20, 0.39] & 0.30 [0.06, 0.57] & 0.55 [0.43, 0.66] & 0.38 [0.26, 0.51] \\
$v_5$ & 0.67 [0.57, 0.78] & 0.33 [0.22, 0.43] & 0.75 [0.65, 0.84] & 0.25 [0.16, 0.35] \\
\bottomrule
\end{tabular}
\end{table}

\noindent On non-figure tasks the judges also accept fewer correct attempts
($\hat\eta$ 0.55 and 0.58), so their margins are no larger than the free
verifiers'. The four scaffold contrasts (panel B of Table~\ref{tab:verifiers}) on non-figure
tasks are
$+0.12$ [0.06, 0.20], $+0.08$ [0.004, 0.18], $+0.11$ [0.03, 0.20] and $+0.09$
[0.02, 0.16], all above zero.

\paragraph{Where the scaffold effect comes from} Self-debugging raises the
share of wrong attempts that write the required output from 0.51 to 0.84
(DeepSeek; $+0.33$ [0.25, 0.42]) and from 0.71 to 0.92 (Claude; $+0.21$ [0.13,
0.28]). Restricted to wrong attempts that write it, the four contrasts (panel B of
Table~\ref{tab:verifiers}) are $+0.02$ [$-0.02$, 0.05], $-0.04$ [$-0.08$, $-0.01$], $+0.01$
[$-0.03$, 0.04] and $+0.02$ [$-0.04$, 0.08]. An exact shift-share
decomposition assigns more than the whole unrestricted contrast to this change
in composition. The restricted comparison is between differently selected wrong
programs, so it rules out a large residual effect, not a small one.

\paragraph{Every row of the forfeiture test} Table~\ref{tab:e4rows} gives
the paired differences with the OLS slope of measured on
predicted forfeiture across the verifier-by-stratum cells, from a fit that
includes an intercept, each with the 95\% interval of its permutation null
(300 within-pair permutations). CIs resample repositories (10,000 draws).

\begin{table}[t]
\centering\small
\caption{Every row of the forfeiture test (judge input FI): paired difference
and OLS slope of measured on predicted forfeiture, with 95\% intervals.}
\label{tab:e4rows}
\begin{tabular}{@{}lccccc@{}}
\toprule
& difference & 95\% CI & null 95\% & slope & null 95\% \\
\midrule
Pooled (primary)          & $+0.002$ & [$-0.020$, 0.024] & [$-0.018$, 0.017] & 0.99 & [0.94, 1.07] \\
$v_1$ executes            & $+0.004$ & [$-0.025$, 0.034] & [$-0.022$, 0.021] & 0.97 & [0.91, 1.10] \\
$v_2$ schema valid        & $+0.006$ & [$-0.024$, 0.038] & [$-0.022$, 0.022] & 0.95 & [0.91, 1.10] \\
$v_3$ same-family judge   & $-0.001$ & [$-0.019$, 0.015] & [$-0.018$, 0.016] & 1.03 & [0.89, 1.11] \\
$v_4$ cross-family judge  & $-0.004$ & [$-0.020$, 0.010] & [$-0.018$, 0.020] & 1.03 & [0.89, 1.10] \\
$v_5$ $v_2\vee v_4$       & $+0.006$ & [$-0.024$, 0.038] & [$-0.022$, 0.022] & 0.96 & [0.91, 1.10] \\
same-attempt stratifier   & $-0.003$ & [$-0.015$, 0.014] & [$-0.014$, 0.016] & 1.03 & [0.95, 1.04] \\
persistence limit $K{=}3$ & $-0.003$ & [$-0.019$, 0.015] & [$-0.014$, 0.017] & 1.02 & [0.91, 1.10] \\
\bottomrule
\end{tabular}
\end{table}

\noindent At caps of 3, 5 and 10 the pooled difference is $-0.003$, $-0.001$
and $+0.002$, inside its null interval at every cap, whereas the limiting form
(2) misses the same measurements by $-0.28$, $-0.19$ and $-0.13$.

\paragraph{Robustness of the forfeiture test} The paired difference stays
inside its null when any one verifier ($+0.001$ to $+0.004$) or any one agent
is left out, and with the stratifier computed on the same attempts ($-0.003$
[$-0.015$, 0.014], null [$-0.014$, 0.016]). All 408 pairs, including the four
that lack one judge score, give $+0.001$ [$-0.020$, 0.023]. The minimum
detectable difference at 80\% power is $2.8$ times the permutation-null
standard deviation: $2.8\times0.009154\approx0.026$.

\paragraph{Controls} No verifier has $\hat\alpha\approx0$, so the negative
control is the same-family judge at a score threshold of 90, where
$\hat\alpha=0.021$ and measured forfeiture is 0.025 against 0.025 predicted. A
verifier that rarely accepts wrong attempts forfeits little by construction,
so this control tests the measurement code, not the accounting. A placebo that
shuffles accept bits within each task, forcing $\eta=\alpha$, centers every
verifier's within-task margin on zero (means within $\pm0.002$ over 200
shuffles), where the real within-task margins are 0.28--0.41 ($p=0.005$). A
one-degree-of-freedom trend test over attempt index finds no trend in
correctness ($p=0.31$) or in the schema check's accept bit ($p=0.98$).

\begin{table}[t]
\centering\footnotesize\setlength{\tabcolsep}{4pt}
\caption{Forfeited fraction at $K=10$ by difficulty stratum (judge input FI), the values of Figure~\ref{fig:strata}. Strata are cut on the other agents' solve rate and ordered by the pairs' own mean solve rate $\hat p$. Measured with 95\% repository-bootstrap intervals (stratum membership fixed); predicted by the finite-sample form of Eq.~\eqref{eq:wk}.}
\label{tab:strata}
\begin{tabular}{@{}ccccccc@{}}
\toprule
stratum & pairs & own $\hat p$ & others' $\hat p$ & $v_1$ measured / predicted & $v_3$ measured / predicted & $v_4$ measured / predicted \\
\midrule
1 & 81 & 0.00 & 0.00 & 0.83 [0.78, 0.87] / 0.83 & 0.56 [0.48, 0.66] / 0.55 & 0.50 [0.43, 0.58] / 0.50 \\
2 & 81 & 0.07 & 0.03 & 0.76 [0.66, 0.85] / 0.76 & 0.54 [0.41, 0.69] / 0.54 & 0.54 [0.41, 0.69] / 0.54 \\
3 & 81 & 0.23 & 0.21 & 0.51 [0.36, 0.66] / 0.49 & 0.40 [0.23, 0.58] / 0.40 & 0.33 [0.18, 0.52] / 0.32 \\
4 & 81 & 0.62 & 0.57 & 0.40 [0.24, 0.53] / 0.43 & 0.19 [0.08, 0.35] / 0.22 & 0.16 [0.05, 0.33] / 0.18 \\
5 & 80 & 0.76 & 0.90 & 0.23 [0.04, 0.42] / 0.19 & 0.11 [0.03, 0.24] / 0.11 & 0.10 [0.03, 0.18] / 0.11 \\
\bottomrule
\end{tabular}
\end{table}

\paragraph{Difficulty strata} Table~\ref{tab:strata} gives every value of Figure~\ref{fig:strata}. Each stratum holds
80--81 agent--task pairs, and the prediction lies inside the measured interval
in all 15 plotted strata (largest gap 0.03). From the hardest to the easiest
stratum, forfeiture falls from 0.83 to 0.23 for $v_1$. Under the same-family judge the hardest fifth of
pairs forfeits 0.56 [0.48, 0.66] of its attempts and the easiest fifth 0.11
[0.03, 0.24]. With the slope taken on the pairs' own solve rate, forfeiture
falls at $-0.60$ [$-0.78$, $-0.38$] against $-0.58$ predicted for the
same-family judge, $-0.57$ [$-0.75$, $-0.39$] against $-0.55$ for the
cross-family judge, and $-0.72$ [$-0.91$, $-0.54$] against $-0.72$ for $v_1$.
Strata are cut on the other agents' success on
the task; 121 of the 404 pairs have a key of zero (no other agent solved the
task), and ties keep the pairs' logged order, so the hardest fifth contains no
pair of the fourth agent. With ties broken at random, the same-family judge's
hardest-fifth forfeiture averages 0.58 (range 0.50--0.66) instead of 0.56. The
intervals for the stratum values in Section~\ref{sec:e4} keep each pair's stratum fixed
and resample repositories. Measuring difficulty on the other agents instead of
the pairs' own attempts gives slopes of $-0.52$ [$-0.66$, $-0.33$] against
$-0.51$ predicted (same-family judge), $-0.49$ against $-0.47$ (cross-family)
and $-0.63$ against $-0.64$ ($v_1$), every interval below zero. Pooled over
strata at $K=10$, measured forfeiture is 0.44 [0.35, 0.53] for the same-family
judge, 0.40 [0.33, 0.48] for the cross-family judge and 0.66 [0.58, 0.73] for
$v_1$, each within 0.004 of its prediction.

\paragraph{Allocation at every budget} Yield summed over the 408 pairs,
same-family judge, one replay in the logged order; differences against
\textsc{Uniform} with 95\% intervals (4,000 repository resamples;
Table~\ref{tab:alloc}).

\begin{table}[t]
\centering\small
\caption{Allocation policies at every budget (same-family judge).}
\label{tab:alloc}
\begin{tabular}{@{}lcccc@{}}
\toprule
attempts per pair & 1 & 2 & 3 & 5 \\
\midrule
\textsc{Uniform}  & 110 & 125 & 132 & 136 \\
\textsc{Adaptive} & 110 & 117 & 117 & 119 \\
\textsc{Rotation} & 110 & 132 & 141 & 145 \\
\textsc{Index}    & 111 & 138 & 143 & 145 \\
Online index      & 117 & 139 & 143 & 145 \\
\textsc{Oracle}   & 145 & 145 & 145 & 145 \\
\midrule
\textsc{Index} $-$ \textsc{Uniform} & $+1$ [$-13$, 16] & $+13$ [4, 19] & $+11$ [5, 18] & $+9$ [3, 16] \\
\bottomrule
\end{tabular}
\end{table}

\noindent \textsc{Rotation} serves open pairs in turn, up to the ten logged attempts per pair; the online
index re-ranks after every attempt by a prior from the other agents' attempts
updated with the pair's own rejections; at three attempts per pair it gains
$+11$ [5, 17]. At five attempts per pair every policy
that serves pairs to closure coincides. Averaged over 200 random attempt
orders, \textsc{Index} gains $+8.9$ (order SD 2.2) and \textsc{Rotation} $+9.3$. Ranking each pair on half of its attempts and replaying the other half,
averaged over both halves, gains $+15.5$
[8.5, 21.0] at one attempt per pair, $+11.5$ [6.5, 17.0] at two and $+6.5$
[2.5, 11.5] at three, where \textsc{Rotation} does as well. Ranking by $\hat r$ gives
\textsc{Index}'s order, because with one $\hat\eta$ and one $\hat\alpha$ per verifier
$\hat p$ is monotone in $\hat q$; in one budget over all 408 pairs, global and
per-agent rates give the same gain ($+9$ [5, 16]). Priced in dollars, solver
plus verifier, \textsc{Index} gains $+9$ and $+16$ for the two judges and
\textsc{Adaptive} loses 15 and 10.

\paragraph{Cost of false accepts at a fixed budget} Each policy of
Table~\ref{tab:policies} is replayed twice at 1,224 attempts (three per pair): with the
verifier's accept bits and with the reference bits (accept and correct). The
rankings and the adaptive caps come from the verifier's bits in both replays, so
only the stopping rule differs. Without false accepts tasks do not close early,
so the capped policies spend more of the budget (\textsc{Uniform}: 975 rather
than 730 attempts under the same-family judge). Intervals: paired repository
bootstrap, 4,000 draws.

\begin{center}\footnotesize\setlength{\tabcolsep}{2.5pt}
\begin{tabular}{@{}lcccccc@{}}
\toprule
 & \multicolumn{3}{c}{same-family judge $v_3$} & \multicolumn{3}{c}{cross-family judge $v_4$}\\
\cmidrule(lr){2-4}\cmidrule(l){5-7}
policy & $v$ & ref. & lost [95\% CI] & $v$ & ref. & lost [95\% CI]\\
\midrule
\textsc{Uniform} & 132 & 159 & 27 [15, 42] & 129 & 157 & 28 [16, 42] \\
\textsc{Adaptive} & 117 & 119 & 2 [0, 5] & 119 & 122 & 3 [0, 6] \\
\textsc{Rotation} & 141 & 167 & 26 [9, 44] & 141 & 167 & 26 [8, 45] \\
\textsc{Index} & 143 & 156 & 13 [$-13$, 46] & 147 & 155 & 8 [$-18$, 42] \\
\textsc{Oracle} & 145 & 199 & 54 [36, 75] & 148 & 202 & 54 [35, 74] \\
\bottomrule
\end{tabular}
\end{center}

\paragraph{Shared-task team replay} Table~\ref{tab:team} reports it. The four agents form one team with one budget
of 1,224 attempts over the 102 tasks. A policy picks an open task and an agent,
and the agent's next logged attempt on that task is replayed. An accept by any
agent closes the task for all four, and the task ships once. \textsc{Uniform}
caps each agent at three attempts per task, with the agents of a task taking
turns; \textsc{Rotation} does the same up to the ten logged attempts. The label-free
\textsc{Index} serves the open agent--task unit with the highest $q_a m_0/(m_0+u)$, where
$q_a$ is the agent's accept rate on the other repositories, $u$ its rejections
on the task and $m_0=10$; it never reads other agents' attempts on the same
task. \textsc{Oracle} serves tasks in descending best true yield rate. ``Lost'' is
the gain in correct shipments when each policy is replayed with the reference
bits and the same rankings. With a single agent the replay reproduces the
per-agent replays of Table~\ref{tab:policies} exactly. Intervals: repository
bootstrap, 4,000 draws. Over all 24 turn orders of the agents within a task,
\textsc{Uniform} ships 36--44 correct artifacts under
the same-family judge and 42--45 under the cross-family judge.

\begin{table}[t]
\centering\footnotesize
\caption{Shared-task team replay at 1,224 attempts over 102 tasks (judge input FI).
Correct: tasks shipped with a correct artifact; prec.: share of shipped tasks that are
correct; cov.: share of tasks shipped; spent: attempts used; lost: additional correct
shipments without false accepts.}
\label{tab:team}
\begin{tabular}{@{}lcccccc@{}}
\toprule
policy & correct [95\% CI] & prec. & cov. & spent & vs \textsc{Uniform} & lost [95\% CI]\\
\midrule
\multicolumn{7}{@{}l}{\emph{same-family judge $v_3$}}\\
\textsc{Uniform} & 42 [28, 59] & 0.47 & 0.87 & 358 & -- & 15 [8, 23] \\
\textsc{Rotation} & 45 [29, 63] & 0.47 & 0.93 & 637 & $+$3 [0, 8] & 17 [7, 28] \\
\textsc{Index} & 41 [27, 58] & 0.43 & 0.93 & 561 & $-$1 [$-8$, 6] & 22 [8, 34] \\
\textsc{Oracle} & 56 [40, 74] & 0.59 & 0.93 & 602 & $+$14 [8, 21] & 11 [6, 17] \\
\multicolumn{7}{@{}l}{\emph{cross-family judge $v_4$}}\\
\textsc{Uniform} & 45 [30, 62] & 0.51 & 0.87 & 373 & -- & 14 [6, 23] \\
\textsc{Rotation} & 48 [32, 66] & 0.49 & 0.95 & 611 & $+$3 [0, 7] & 16 [7, 26] \\
\textsc{Index} & 45 [30, 62] & 0.46 & 0.95 & 493 & $+$0 [$-8$, 8] & 24 [16, 33] \\
\textsc{Oracle} & 52 [37, 69] & 0.54 & 0.95 & 583 & $+$7 [0, 14] & 19 [12, 27] \\
\bottomrule
\end{tabular}
\end{table}

\paragraph{Selection at other caps} Repeating the selection comparison with
stop-and-ship capped at 2, 3 and 5 attempts (and selection matched to each)
gives the same pattern for both judges: always-ship selection trades precision
for yield (at a cap of 2, same-family judge: yield $+0.040$ [0.006, 0.083],
precision $-0.108$ [$-0.155$, $-0.062$]) and thresholded selection trades
yield for precision; neither beats stop-and-ship on both.

\paragraph{Judge threshold} Replaying stop-and-ship with the judges'
acceptance threshold at 10, 30, 50, 70 and 90, correct shipments per attempt
stay within 2.5\% of their order-free expectation and inside its permutation
interval at every threshold, as Lemma~\ref{lem:wald} requires. The five thresholds reuse
the same attempts.

\paragraph{Multiplicity} With Holm correction across the five secondary tests
(same-family judge), the regressivity test ($p<10^{-3}$) and the allocation
replay ($p<0.04$) reject their nulls, and the yield-per-attempt and family
comparisons do not (adjusted $p\ge0.55$). The selection comparison rejects
that the regimes coincide ($p<0.004$, Bonferroni over its four bootstrap
tests), although its always-ship yield difference alone does not
(Holm-adjusted $p=0.73$; unadjusted 0.24). The cross-family judge gives the
same decisions.

\paragraph{Without the 13 reference-fail tasks} On the remaining 89 tasks (28
repositories): the forfeiture test gives $+0.004$ [$-0.023$, $0.026$], null
[$-0.020$, $0.021$]; the same-family judge's margin is 0.32 [0.20, 0.44]; the
scaffold contrasts span 0.05--0.20, all above zero; the regressivity slope is
$-0.65$ [$-0.87$, $-0.46$] (predicted $-0.62$), with strata 0.60 and 0.08; the
yield-per-attempt, cap-sweep, trend, selection and allocation results and the
Holm decisions are unchanged. The one change: the cross-family judge's
correlation of false accepts with difficulty is $-0.09$ [$-0.23$, $0.03$], the
same-family judge's $-0.16$ [$-0.28$, $-0.02$].

\paragraph{Qualitative review} Of the twenty accepted-but-wrong artifacts, eleven
are figures: in three the error is plain in the image the judge saw (a
histogram that counts the test file's $-999$ placeholders as data; a
frequency band drawn flat at zero), in six it shows only beside the reference,
and two were accepted by the text-only judge. Of the other nine, three break
an output contract the instruction never states, three depart visibly from the
instruction, two are correct work the benchmark grades wrong, and one has
plausible output with wrong numbers. Five of these nine are disputable: the
three that break an unstated contract and the two that are correct work. Of the
twenty tasks a budget-limited team
abandons first, nine are solved rarely or never (eight never), so abandoning
them is right; in six the judge sees correct work and scores it low; in five
the gold label itself is doubtful. None is abandoned because the judge could
not see the evidence.

Both samples were drawn by code with a fixed seed before reading them: ten
accepted-but-wrong artifacts per judge, at most one per task, balanced across
the four agents, and as abandoned first the twenty tasks with the lowest mean
service rank under \textsc{Index} with the same-family judge at three attempts per pair. Fifteen
of the twenty artifacts come from figure tasks; the eleven counted as figures
fail on the figure itself.

\FloatBarrier
\end{document}